\documentclass[a4paper,11pt]{article}
\usepackage{jheppub}
\usepackage{subcaption}

\title{Dark Matter and Leptogenesis in a Dynamical Scotogenic Linear and Inverse Seesaw Model}

\author[a,b]{Asmaa Abada,}
\affiliation[a]{Pôle Théorie, Laboratoire de Physique des 2 Infinis Irène Joliot-Curie (UMR 9012), CNRS/IN2P3\\
15 Rue Georges Clemenceau, 91400 Orsay, France}
\affiliation[b]{Institut Universitaire de France (IUF), Paris, France}
\emailAdd{asmaa.abada@ijclab.in2p3.fr}

\author[c]{Nicolás Bernal,}
\affiliation[c]{New York University Abu Dhabi\\
PO Box 129188, Saadiyat Island, Abu Dhabi, United Arab Emirates}
\emailAdd{nicolas.bernal@nyu.edu}

\author[d,e,f]{A.~E.~Cárcamo~Hernández}
\affiliation[d]{Universidad Técnica Federico Santa María, Casilla 110-V, Valparaíso, Chile}
\affiliation[e]{Centro Científico-Tecnológico de Valparaíso, Casilla 110-V, Valparaíso, Chile}
\affiliation[f]{Millennium Institute for Subatomic Physics at the High-Energy Frontier, SAPHIR, Chile}
\emailAdd{antonio.carcamo@usm.cl}

\author[d,f]{\\Nicolás A. Pérez-Julve,}
\emailAdd{nicolasperezjulve@gmail.com}

\author[a]{Salvador Urrea}
\emailAdd{salvador.urrea@ijclab.in2p3.fr}

\abstract{We investigate the dark matter and leptogenesis phenomenology of a dynamical scotogenic model in which active neutrino masses arise from the interplay of the linear and inverse seesaw mechanisms at the two-loop level. The model extends the Standard Model symmetry by a local $U(1)'$ and discrete $\mathbb{Z}_3 \otimes \mathbb{Z}_4$ symmetries. The residual discrete symmetries ensure the radiative nature of the dynamical seesaw mechanism as well as the stability of two independent dark sectors, allowing for multi-component dark matter involving scalar and fermionic candidates. Using the MultiNest algorithm, we identify regions of parameter space reproducing the observed dark matter relic abundance while satisfying neutrino oscillation, charged lepton flavor violation, direct detection and collider constraints. Furthermore, we show that the pseudo-Dirac heavy neutrinos can accommodate successful leptogenesis at the TeV scale in regions of parameter space that also reproduce the observed dark matter relic abundance.}

\begin{document}
\begin{flushright}
\end{flushright}
\maketitle

\section{Introduction}
Despite its success, the Standard Model (SM) cannot provide a complete description of Nature. In fact, within the SM, neutrinos remain massless, in contrast with neutrino oscillation data, which require non-vanishing neutrino masses and lepton mixing. Moreover, the SM lacks a viable dark matter (DM) candidate and cannot account for the observed baryon asymmetry of the Universe (BAU). These three problems have historically motivated different extensions of the SM, although the possibility that they may ultimately be different manifestations of the same New-Physics sector is particularly appealing.

A minimal and particularly elegant way of accounting for the smallness of active neutrino masses is to enlarge the SM by right-handed Majorana neutrinos, giving rise to the type-I seesaw mechanism~\cite{Minkowski:1977sc, Yanagida:1979as, Glashow:1979nm, Mohapatra:1979ia, Schechter:1980gr, Schechter:1981cv, Gell-Mann:1979vob}. In its conventional realization, the suppression of the active-neutrino masses is associated with either a very large Majorana scale or with very small neutrino Yukawa couplings, making the new states difficult to probe experimentally.  After Sakharov identified the conditions required for the dynamical generation of a baryon asymmetry~\cite{Sakharov:1967dj}, it was shown that the out-of-equilibrium, CP-violating decays of heavy Majorana neutrinos can first generate a lepton asymmetry, part of which is subsequently converted into a baryon asymmetry by electroweak sphaleron processes~\cite{Fukugita:1986hr}. Leptogenesis therefore established a particularly appealing link between the origin of neutrino masses and the matter--antimatter asymmetry of the Universe. However, in its standard thermal realization, this mechanism is again naturally associated with a high New-Physics scale.

This observation provided additional motivation to investigate neutrino mass mechanisms operating closer to experimentally accessible energies. In particular, the inverse seesaw (ISS)~\cite{Wyler:1982dd, Mohapatra:1986bd, GonzalezGarcia:1988rw, Akhmedov:1995ip, Akhmedov:1995vm, Malinsky:2009df, Abada:2014vea} and the linear seesaw (LSS)~\cite{Barr:2003nn, Malinsky:2005bi} introduce additional sterile fermions and an approximate lepton-number symmetry. In these constructions, the smallness of the active-neutrino masses is controlled by small lepton-number-violating (LNV) parameters, allowing the characteristic seesaw scale to be significantly lower and the active--heavy mixing to be orders of magnitude larger than in type-I seesaw realizations. The approximate conservation of the lepton number also leads to heavy pseudo-Dirac neutrinos with small mass splittings. This structure is particularly interesting for leptogenesis, as CP asymmetry can be resonantly enhanced when two heavy Majorana states become nearly degenerate~\cite{Pilaftsis:1997jf}. Nevertheless, although the small LNV parameters of the ISS and LSS are technically natural in the 't Hooft's sense, their origin remains unexplained in the minimal realizations.

Radiative neutrino-mass models provide a possible dynamical explanation for this additional hierarchy. In these constructions, symmetries forbid the relevant neutrino-mass or LNV terms at tree level, while allowing them to arise through quantum corrections~\cite{Balakrishna:1988ks, Ma:1988fp, Ma:1989ys, Ma:1990ce, Ma:1998dn, Tao:1996vb, Ma:2006km, Gu:2007ug, Ma:2008cu}. An important consequence is that the same preserved discrete symmetries responsible for the radiative suppression can also stabilize new electrically neutral particles transforming non trivially under these symmetries. This observation lies at the heart of scotogenic models, where the generation of active neutrino masses and the existence of a dark sector become intimately connected~\cite{Ma:2006km}. When applied to low-scale seesaw mechanisms, the small LNV parameters can therefore be radiatively generated rather than introduced by hand, while some of the particles running in the corresponding loops can become viable scalar or fermionic DM candidates~\cite{Ma:2009gu, Bazzocchi:2010dt, Okada:2012np, Dev:2012sg, Guo:2012ne, Law:2012mj, Baldes:2013eva, Fraser:2014yha, Wang:2015saa, Ahriche:2016acx, Das:2017ski, CarcamoHernandez:2018hst, Mandal:2019oth, CarcamoHernandez:2019lhv, Hernandez:2021uxx, Hernandez:2021xet, Hernandez:2021kju, Abada:2021yot, Nomura:2021adf, Abada:2022dvm, CarcamoHernandez:2023atk, Bonilla:2023egs, Bonilla:2023wok, Abada:2023zbb, Batra:2023bqj, Binh:2024lez, CarcamoHernandez:2024edi, Pathak:2024sei, Nomura:2024vus, Wang:2024qhe, Benitez-Irarrazabal:2025atb, Huong:2025uwx, Jangid:2025krp, Okada:2025adm, Huong:2026wzc, Okada:2026ypw, Abada:2026ons, Batra:2026leq}.

The same framework can thus connect the smallness of neutrino masses, DM stability, and the LNV structure relevant for low-scale leptogenesis. Low-scale spontaneous leptogenesis and multicomponent DM have also been explored within a dynamical scotogenic framework in \cite{Datta:2026aks}.

Gauge extensions of the SM provide an additional bridge between these sectors. Among the simplest possibilities is the enlargement of the gauge group by an extra $U(1)'$ symmetry, whose spontaneous breaking gives rise to a massive new neutral gauge boson, $Z'$. Such extensions have long been studied in connection with grand-unified theories, $B-L$ constructions, and other BSM scenarios~\cite{Langacker:2008yv}. Although $Z'$ bosons are traditionally searched for through precision measurements and dilepton resonances at colliders, they can play an equally important role in cosmology when dark-sector particles carry the new gauge charge. In this case, $Z'$-mediated annihilation processes provide an additional mechanism to control the thermal DM relic abundance. This leads to an interesting complementarity between cosmology and laboratory searches, since the same combination of the $Z'$ mass and gauge coupling governing DM annihilation is constrained by LEP and collider measurements~\cite{LEP:2004xhf, Carena:2004xs, Das:2021esm, ATLAS:2019erb, CMS:2021ctt}.

In Ref.~\cite{Abada:2025ozu} we proposed a scotogenic realization in which the tiny active-neutrino masses arise from the interplay of the linear and inverse seesaw mechanisms (LISS) at two-loop level. The SM gauge symmetry is extended by a local $U(1)'$ symmetry and the discrete $\mathbb{Z}_3\otimes\mathbb{Z}_4$ symmetries, while the particle content is enlarged by additional gauge-singlet scalars and neutral fermions. The LNV parameters associated with both the linear and inverse seesaw contributions are dynamically generated at the two-loop level. After spontaneous symmetry breaking (SSB), residual discrete symmetries remain exact, ensuring both the radiative realization of the LISS mechanism and the stability of the dark sector. In Reference~\cite{Abada:2025ozu} studied in detail the neutrino sector and the particle-physics phenomenology of this construction, including neutrino oscillation data, charged-lepton-flavor violation (cLFV), theoretical consistency conditions and collider constraints. The next natural question is whether the same model can also provide a consistent cosmological history.

In the present work, we address this question by studying the implications for DM and leptogenesis of the model. The residual symmetries divide the stable states into two independent dark sectors, allowing for both single-component and two-component DM configurations involving scalar and/or fermionic states. We investigate the regions of parameter space in which the total DM relic abundance successfully reproduces the observed value, $\Omega_{\rm DM}h^2 \simeq 0.12$~\cite{Planck:2018vyg}, and study the different mechanisms controlling freeze-out. Due to the dimensionality of the parameter space, we make use of MultiNest~\cite{Feroz:2008xx, Feroz:2013hea} to efficiently scan regions that reproduce the measured DM relic abundance, together with a parameter-importance analysis to identify which parameters have the greatest impact. Finally, we return to the second cosmological consequence of the LISS structure and investigate whether the pseudo-Dirac heavy-neutrino sector, whose small mass splittings originate from the same LNV parameters responsible for neutrino masses, can account for the observed baryon asymmetry through leptogenesis.

The remainder of the paper is organized as follows. In section~\ref{Sec:Summary_model}, we summarize the model, including its symmetry structure, fermion and scalar sectors, and the phenomenological constraints relevant for the present analysis. Section~\ref{Sec:Dark_matter} is devoted to the DM phenomenology and the different single- and multi-component configurations. In Section~\ref{Sec:leptogenesis}, we discuss the generation of baryon asymmetry through leptogenesis. In Section~\ref{sec:leptogenesis_and_dm}, we present the cosmological interplay between DM and leptogenesis. Finally, we summarize our main results and conclude in Section~\ref{Sec:Conclusions}. The explicit two-loop expressions for the radiative LISS parameters are given in Appendix~\ref{app:liss_parameters}, the details of the numerical scan of the parameter space are collected in Appendix~\ref{app:numerical_scan}, while the explicit expressions for leptogenesis are reported in Appendix~\ref{app:leptogenesis_rates}.

\section{The model}\label{Sec:Summary_model}
In this section, we summarize the main features of the model introduced in Ref.~\cite{Abada:2025ozu}, which provides a dynamical realization of the linear and inverse seesaw mechanisms at the two-loop level. We begin by reviewing the symmetry structure and particle content that define the model. We then describe how these ingredients generate the fermion mass spectrum, with particular emphasis on the neutrino sector. Next, we discuss the scalar potential and the resulting scalar mass spectrum. Finally, we summarize the main theoretical, neutrino-oscillation, and cLFV constraints derived in the previous work, which will also be imposed throughout the present analysis.

\subsection{Symmetries and particle content}
The model corresponds to a minimal extension of the inert doublet model, with the scalar sector enlarged by the gauge-singlet fields $\varphi$, $\xi$, $\chi$, $\rho$, and $\sigma$, while the fermion sector is supplemented by the neutral states $\nu_R$, $N_R$, $\Psi_L$, $\Psi_R$, $\tilde{\Psi}_R$, and the heavy Dirac neutral leptons $\Omega_L$ and $\Omega_R$. The SM gauge symmetry is further extended by a local $U(1)'$ symmetry and the discrete symmetries $\mathbb{Z}_3\otimes\mathbb{Z}_4$.

The fields $\phi$, $\sigma$, and $\rho$ develop non-vanishing vacuum expectation values (VEVs), $\langle\phi^0\rangle = v_\phi/\sqrt{2}$, $\langle\sigma\rangle = v_\sigma/\sqrt{2}$, and $\langle\rho\rangle = v_\rho$, respectively, leading to the following spontaneous symmetry-breaking pattern
\begin{align}
    & SU(3)_C\otimes SU(2)_L\otimes U(1)_Y\otimes U(1)'\otimes \mathbb{Z}_3\otimes \mathbb{Z}_4 \nonumber \\
    & \hspace{20mm}\Downarrow v_\sigma, v_\rho  \notag \\
    & SU(3)_C\otimes SU(2)_L\otimes U(1)_Y\otimes \underbrace{\widetilde{\mathbb{Z}}_6}_{\text{remnant of }U(1)'} \otimes \mathbb{Z}_3\otimes \underbrace{\mathbb{Z}_2}_{\mathbb{Z}_4\to\mathbb{Z}_2}  \nonumber\\
    & \hspace{20mm}\Downarrow v_\phi  \notag \\
    & SU(3)_C\otimes U(1)_{\text{em}}\ \otimes \widetilde{\mathbb{Z}}_6\otimes \mathbb{Z}_3\otimes \mathbb{Z}_2\,. \nonumber
\end{align}
The spontaneous breaking of the $U(1)'$ and $\mathbb{Z}_4$ symmetries occurs at the TeV scale, triggered by the VEVs of the scalar fields $\sigma$ and $\rho$, respectively. After SSB, the local $U(1)'$ is reduced to a remnant $\widetilde{\mathbb Z}_6$ symmetry that contains the matter-parity subgroup $\widetilde{\mathbb Z}_2 \subset \widetilde{\mathbb Z}_6$. The corresponding $\widetilde{\mathbb Z}_2$ charges are given by $(-1)^{3 Q_{U(1)'} + 2s}$, where $Q_{U(1)'}$ denotes the $U(1)'$ charge and $s$ the spin of the particle. The $\mathbb Z_4$ symmetry is also broken down to an independent preserved $\mathbb Z_2$, while $\mathbb Z_3$ remains exact. These residual symmetries are crucial both for the radiative realization of the linear and ISS mechanisms and for ensuring the stability of the scalar and fermionic DM candidates. Examples of related mechanisms for DM stability based on remnants of spontaneously broken continuous flavor symmetries have been explored in~\cite{AristizabalSierra:2014irc,Bhattacharya:2016lts,CarcamoHernandez:2020ehn,Nam:2020twn,Hernandez:2021zje,Leite:2023gzl,VanDong:2023xmf,CarcamoHernandez:2025yny,VanLoi:2025fmy,VanLoi:2026vqn,Duy:2026kxv,FernandezNavarro:2026lkp,Landini:2026fwq}. The other scalar fields $\eta$, $\xi$, $\chi$, and $\varphi$, corresponding to non trivial $\widetilde{\mathbb{Z}}_2\otimes\mathbb{Z}_3$ states, do not acquire VEVs.

The complete particle content and the corresponding transformation properties under $SU(3)_C \otimes SU(2)_L \otimes U(1)_Y \otimes U(1)' \otimes \mathbb{Z}_3 \otimes \mathbb{Z}_4$, together with the discrete residual symmetries, are summarized in Table~\ref{model}.
\begin{table}[h!]
    \renewcommand{\arraystretch}{1.3} 
    \centering
    \resizebox{\textwidth}{!}{%
    \begin{tabular}{|c||c|c|c|c|c|c|c|c|c|c|c|c|c|c|c|c|c|c|c|}
        \hline
        Field & $q_{iL}$ & $u_{iR}$ & $d_{iR}$ & $l_{iL}$ & $l_{iR}$ & $\nu _R$ & $N_R$ & $\Psi _L$ & $\Psi _R$ & $\tilde{\Psi}_R$ & $\Omega _L$ & $\Omega _R$ & $\phi $ & $\eta $ & $\varphi $ & $\xi $ & $\chi $ & $\sigma $ & $\rho $ \\ \hline\hline
        $SU(3)_C$ & $\mathbf{3}$ & $\mathbf{3}$ & $\mathbf{3}$ & $\mathbf{1}$ & $\mathbf{1}$ & $\mathbf{1}$ & $\mathbf{1}$ & $\mathbf{1}$ & $\mathbf{1}$ & $\mathbf{1}$ & $\mathbf{1}$ & $\mathbf{1}$ & $\mathbf{1}$ & $\mathbf{1}$ & $\mathbf{1}$ & $\mathbf{1}$ & $\mathbf{1}$ & $\mathbf{1}$ & $\mathbf{1}$ \\ \hline
        $SU(2)_L$ & $\mathbf{2}$ & $\mathbf{1}$ & $\mathbf{1}$ & $\mathbf{2}$ & $\mathbf{1}$ & $\mathbf{1}$ & $\mathbf{1}$ & $\mathbf{1}$ & $\mathbf{1}$ & $\mathbf{1}$ & $\mathbf{1}$ & $\mathbf{1}$ & $\mathbf{2}$ & $\mathbf{2}$ & $\mathbf{1}$ & $\mathbf{1}$ & $\mathbf{1}$ & $\mathbf{1}$ & $\mathbf{1}$ \\ \hline
        $U(1)_Y$ & $\tfrac{1}{6}$ & $\tfrac{2}{3}$ & $-\tfrac{1}{3}$ & $-\frac12$ & $-1$ & $0$ & $0$ & $0$ & $0$ & $0$ & $0$ & $0$ & $\frac12$ & $-\frac12$ & $0$ & $0$ & $0$ & $0$ & $0$ \\ \hline
        $U(1)'$ & $\tfrac{1}{3}$ & $\tfrac{1}{3}$ & $\tfrac{1}{3}$ & $-1$ & $-1$ & $-1$ & $1$ & $1$ & $-1$ & $-1$ & $-2$ & {$-2$} & $0$ & $0$ & $0$ & $-1$ & {$3$} & $2$ & $0$ \\ \hline
        $\mathbb{Z}_3$ & $0$ & $0$ & $0$ & $0$ & $0$ & $0$ & $0$ & $1$ & $1$ & {$0$} & $-1$ & $-1$ & $0$ & $-1$ & $1$ & $1$ & $-1$ & $0$ & $0$ \\ \hline
        $\mathbb{Z}_4$ & $0$ & $0$ & $0$ & $0$ & $0$ & $0$ & $0$ & $0$ & $0$ & {$1$} & $1$ & {$1$} & $0$ & $0$ & $0$ & {$1$} & {$-1$} & {$2$} & {$2$} \\ \hline \hline
        $\widetilde{\mathbb{Z}}_6$ & $1$ & $1$ & $1$ & $3$ & $3$ & $3$ & $3$ & $3$ & $3$ & $3$ & $0$ & $0$ & $0$ & $0$ & $0$ & $3$ & $3$ & $0$ & $0$ \\ \hline
        $\widetilde{\mathbb{Z}}_2$ & $0$ & $0$ & $0$ & $0$ & $0$ & $0$ & $0$ & $0$ & $0$ & $0$ & $1$ & $1$ & $0$ & $0$ & $0$ & $1$ & $1$ & $0$ & $0$ \\ \hline
        $\mathbb{Z}_2$ & $0$ & $0$ & $0$ & $0$ & $0$ & $0$ & $0$ & $0$ & $0$ & {$1$} & $1$ & $1$ & $0$ & $0$ & $0$ & $1$ & $1$ & $0$ & $0$ \\ \hline
    \end{tabular}
    }
    \caption{Particle charge assignments under $SU(3)_C \otimes SU(2)_L \otimes U(1)_Y \otimes U(1)' \otimes \mathbb{Z}_3 \otimes \mathbb{Z}_4$ and the residual discrete symmetries after spontaneous breaking. The model itself is summarized on the 6 first rows of the table. Here $i = 1$, 2, 3 and for completeness $\widetilde{\mathbb{Z}}_6$ is the remnant of $U(1)'$, $\widetilde{\mathbb{Z}}_2$ is its matter-parity subgroup, and $\mathbb{Z}_2$ is the subgroup preserved after $\mathbb{Z}_4$ breaking.}
    \label{model}
\end{table}

\subsection{Neutral fermions mass generation}
\label{sec:fermionic_masses}
With the particle content and symmetries shown in Table~\ref{model}, the following Yukawa interactions and mass terms are allowed:
\begin{align}
    -\mathcal{L}_Y^{(\nu)} =& \sum_{i=1}^3 (y_\nu)_i\, \overline{l_{iL}}\, \widetilde{\phi}\, \nu_R  +  M_N\, \overline{\nu_R}\, N_R^C +  \sum_{i=1}^3 (y_\Psi)_{i1}\, \overline{l_{iL}}\, \eta\, \Psi_R +  y_N\, \overline{\Psi_L}\, \varphi\, N_R \nonumber\\
    & +  y_\Omega\, \overline{\Omega_L}\, \xi\, \Psi_R  +  (z_\Psi)_1\, N_R\, \varphi^*\, \overline{\Psi_R^C}  +  m_\Omega\, \overline{\Omega_L}\, \Omega_R \nonumber\\
    & +  (z_\Psi)_2\, \sigma\, \overline{\tilde{\Psi}_R^C}\, \tilde{\Psi}_R  +  z_\Omega\, \overline{\Psi_L}\, \chi\, \Omega_R  +  \text{H.c.}\, .
    \label{eq:Yukawa_lagrangian}
\end{align}

\begin{figure}[h!]
    \centering
    \begin{tabular}{cc}
        \includegraphics[width=0.47\textwidth]{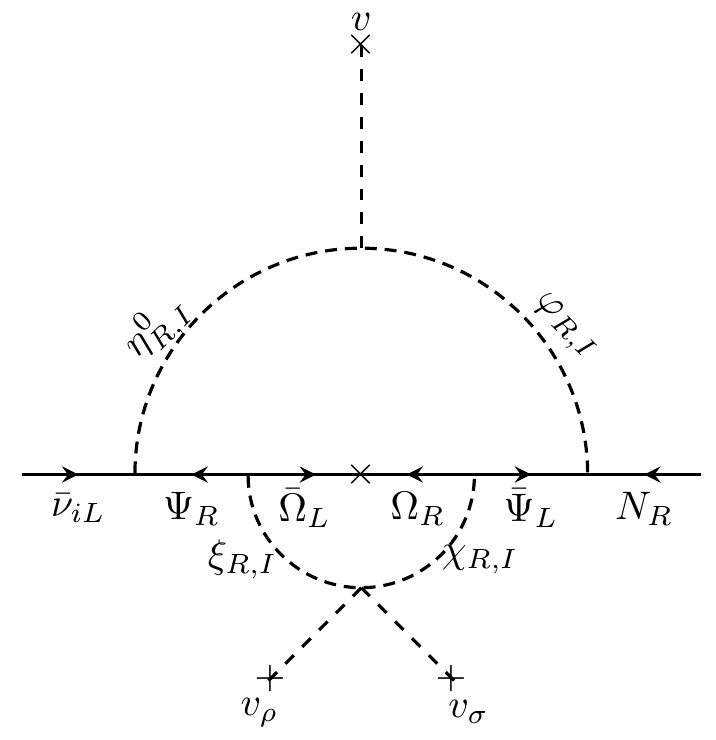} &
        \includegraphics[width=0.47\textwidth]{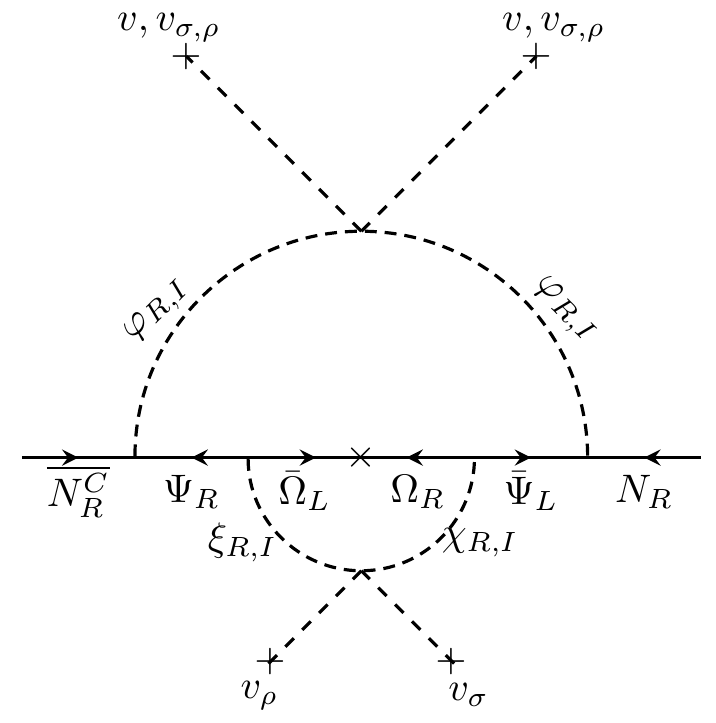} \\
        (a) & (b)
    \end{tabular}
    \caption{Two-loop diagrams for the neutrino mass submatrix $\varepsilon$ (a) and for the lepton number violating Majorana mass term $\mu$ (b). Here $i = 1$, 2, 3.}
    \label{epdiagram}
\end{figure}

The above given neutrino Yukawa terms of Eq.~\eqref{eq:Yukawa_lagrangian} yield the following neutrino mass terms:
\begin{align}
    -\mathcal{L}_{\text{mass}}^{(\nu)} &= \frac12
    \begin{pmatrix}
        \overline{\nu_L^C} & \overline{\nu_R} & \overline{N_R}
    \end{pmatrix}
    M_{\nu}
    \begin{pmatrix}
        \nu_L \\
        \nu_R^C \\
        N_R^C
    \end{pmatrix}
    +\text{H.c.} \nonumber\\
    &= m_D\, \overline{\nu_L}\, \nu_R + \varepsilon\, \overline{\nu_L}\, N_R + M\, \overline{\nu_R^C}\, N_R + \frac12\, \mu\, \overline{N_R^C}\, N_R +\text{H.c.,}
    \label{eq:Mass-Matr2}
\end{align}
where $m_{D_i} \equiv (y_\nu)_i\, \frac{v}{\sqrt{2}}$ with $i = 1$, 2, 3 is the Dirac mass column vector. The small active-neutrino masses arise from a combination of the linear and inverse seesaw mechanisms. The full neutrino mass matrix, in the basis $\left(\nu_L, \nu_R^C, N_R^C\right)$, takes the form: 
\begin{equation}
    M_\nu=\left( 
    \begin{array}{ccc}
        0 & m_D & \varepsilon  \\ 
        m_D^{T} & 0 & M \\ 
        \varepsilon ^{T} & M & \mu 
    \end{array}
    \right) ,  
    \label{eq:Mnufull}
\end{equation}%
where $\nu_{L_i}$ ($i = 1$, 2, 3) are active neutrinos, while $\nu _R$ and $N_R$ are sterile ones. Their lepton numbers are $L(\nu_L)=L(\nu_R)=-L(N_R)=1$. Consequently, the sources of lepton number violation are the column vector $\varepsilon$ and the entry $\mu$. For the linear and ISS mechanisms to work properly, the entries of the full neutrino mass matrix in Eq.~\eqref{eq:Mnufull} must satisfy the following hierarchy: $|\mu|,\, |\varepsilon_i| \ll |m_{D_i}| \ll |M|$ (for $i = 1$, 2, 3). The column vector $m_D$ and the entry $M$ arise at tree level, while the column vector $\varepsilon$ and the entry $\mu$ are generated at the two-loop level, as shown in Fig.~\ref{epdiagram}. Their explicit expressions are collected in Eqs.~\eqref{Eq:epsilonterm} and~\eqref{Eq:muterm} of Appendix~\ref{app:liss_parameters}.

Under the aforementioned hierarchy, the effective light-neutrino mass matrix is given by
\begin{equation}
    m_\nu \simeq \frac{\mu}{M^2}\, m_D\, m_D^T - \frac{m_D\, \varepsilon^T + \varepsilon\, m_D^T}{M}\,,
    \label{eq:light_neutrino_mass}
\end{equation}
where the first and second terms correspond to the inverse and LSS contributions, respectively. For a Dirac example of a rank-two light-mass pattern of neutrino mass matrix, where a dark gauge symmetry forbids one column of the Dirac Yukawa matrix and thereby protects the massless state see Ref. \cite{Dev:2026ddq}. A generalised Casas--Ibarra parametrization for neutrino 
mass matrices of this form, together with a related  one-loop scotogenic realisation, was presented in Ref.~\cite{Herrero-Garcia:2025aox}.

On the other hand, neglecting the mixing between active and sterile neutrinos, the heavy-neutrino mass matrix can be diagonalized as
\begin{equation}
    U_H^T
    \begin{pmatrix}
        0 & M \\
        M & \mu
    \end{pmatrix}
    U_H =
    \begin{pmatrix}
        m_{N^-} & 0 \\
        0 & m_{N^+}
    \end{pmatrix},
    \label{eq:heavy_neutrino_mass}
\end{equation}
where $U_H$ is a unitary matrix. In the limit $|\mu|\ll |M|$, the two heavy neutrinos form a pseudo-Dirac pair with masses
\begin{equation}
    m_{N^\pm} \simeq |M| \pm \frac{|\mu|}{2}\,,
    \label{eq:heavy_neutrino_eigenvalues}
\end{equation}
and a common mass scale $M_N\simeq |M|$. Within this approximation, the small mass splitting between the two states is given by
\begin{equation}
    \Delta M \equiv m_{N^+} - m_{N^-} = |\mu|\,.
    \label{eq:heavy_mass_splitting}
\end{equation}
Within the effective description of the radiatively generated LSS interaction, the Yukawa couplings of the heavy neutrinos to the SM lepton and Higgs doublets are given by
\begin{equation}
    \left(y_{N^-},\, y_{N^+}\right) = \frac{\sqrt{2}}{v} \left(m_D,\, \varepsilon\right) U_H\,.
    \label{eq:lepto_yukawa}
\end{equation}
As we shall discuss in Section~\ref{Sec:leptogenesis}, the pseudo-Dirac nature of the heavy neutrinos and the smallness of the LNV parameters play an important role in the generation of the BAU.

Fermions $\Psi_R$ and $\tilde{\Psi}_R$ transform differently under the symmetries of the model, resulting in distinct mechanisms for the generation of their Majorana masses. In the case of $\tilde{\Psi}_R$, a Majorana mass term is already present in Eq.~\eqref{eq:Yukawa_lagrangian} and is generated after the spontaneous breaking of $U(1)'$, with $\langle\sigma\rangle=v_\sigma/\sqrt{2}$, producing
\begin{equation}
    m_{\tilde{\Psi}_R} = \frac{(z_\Psi)_2\, v_\sigma}{\sqrt{2}}\,.
\end{equation}
By contrast, the $\mathbb{Z}_3$ symmetry forbids a tree-level Majorana mass for $\Psi_R$. Instead, such a term is generated radiatively at one loop through the diagrams shown in Fig.~\ref{epdiagram}. The resulting Majorana mass reads
\begin{align}
    m_{\Psi_R} &= \frac{z_\Omega\, y_\Omega\, m_\Omega}{8 \pi^2} \sum_{p = 1}^2 \Bigg[ (\widetilde{R}_{S_R})_{2p}\, (\widetilde{R}_{S_R})_{1p}\, \frac{m^2_{S_{(p+2) R}}}{m^2_{S_{(p+2) R}} - m_\Omega^2}\, \ln\!\left(\frac{m^2_{S_{(p+2) R}}}{m_\Omega^2}\right) \notag \\
    &\hspace{3cm} -(\widetilde{R}_{S_I})_{2 p}\, (\widetilde{R}_{S_I})_{1p}\, \frac{m^2_{S_{(p+2) I}}}{m^2_{S_{(p+2) I}} -m_\Omega^2}\, \ln\!\left(\frac{m^2_{S_{(p+2) I}}}{m_\Omega^2}\right) \Bigg],
\end{align}
where the scalar masses are defined in the following.

\subsection{The scalar potential} \label{Sec:scalar-potential}
The most general scalar potential invariant under the symmetries of the model is given by:
\begin{align} \label{eq:pot}
V =& 
-\mu_{\phi}^2(\phi^{\dagger}\phi)
-\mu_{\sigma}^2(\sigma^*\sigma)
-\mu_{\rho}^2\rho^2
+\mu_{\eta}^2(\eta^{\dagger}\eta)
+\mu_{\varphi}^2(\varphi^*\varphi)
+\mu_{\xi}^2(\xi^*\xi)
+\mu_{\chi}^2(\chi^*\chi) \nonumber\\[1mm]
&
+ \bigl(A_{\phi\eta\varphi}\,\phi\,\eta\,\varphi + \text{h.c.}\bigr)
+ \lambda_{\phi}(\phi^{\dagger}\phi)^2
+ \lambda_{\sigma}(\sigma^*\sigma)^2
+ \lambda_{\rho}\rho^4
+ \lambda_{\eta}(\eta^{\dagger}\eta)^2
+ \lambda_{\varphi}(\varphi^*\varphi)^2 \nonumber\\[1mm]
&
+ \lambda_{\xi}(\xi^*\xi)^2
+ \lambda_{\chi}(\chi^*\chi)^2
+ \lambda_{\phi\sigma}(\phi^{\dagger}\phi)(\sigma^*\sigma)
+ \lambda_{\phi\rho}(\phi^{\dagger}\phi)\rho^2
+ \lambda_{\rho\sigma}\rho^2(\sigma^*\sigma)
+ \lambda_{\eta\varphi}(\eta^{\dagger}\eta)(\varphi^*\varphi) \nonumber\\[1mm]
&
+ \lambda_{\eta\xi}(\eta^{\dagger}\eta)(\xi^*\xi)
+ \lambda_{\eta\chi}(\eta^{\dagger}\eta)(\chi^*\chi)
+ \lambda_{\varphi\xi}(\varphi^*\varphi)(\xi^*\xi)
+ \lambda_{\varphi\chi}(\varphi^*\varphi)(\chi^*\chi)
+ \lambda_{\xi\chi}(\xi^*\xi)(\chi^*\chi) \nonumber\\[1mm]
&
+ \lambda_{\phi\eta}(\phi^{\dagger}\phi)(\eta^{\dagger}\eta)
+ \lambda'_{\phi\eta}(\phi\,\eta)(\eta^{\dagger}\phi^{\dagger})
+ \lambda_{\phi\varphi}(\phi^{\dagger}\phi)(\varphi^*\varphi)
+ \lambda_{\phi\xi}(\phi^{\dagger}\phi)(\xi^*\xi)
+ \lambda_{\phi\chi}(\phi^{\dagger}\phi)(\chi^*\chi) \nonumber\\[1mm]
&
+ \lambda_{\sigma\eta}(\sigma^*\sigma)(\eta^{\dagger}\eta)
+ \lambda_{\sigma\varphi}(\sigma^*\sigma)(\varphi^*\varphi)
+ \lambda_{\sigma\xi}(\sigma^*\sigma)(\xi^*\xi)
+ \lambda_{\sigma\chi}(\sigma^*\sigma)(\chi^*\chi)
+ \lambda_{\rho\eta}\rho^2(\eta^{\dagger}\eta) \nonumber\\[1mm]
&
+ \lambda_{\rho\varphi}\rho^2(\varphi^*\varphi)
+ \lambda_{\rho\xi}\rho^2(\xi^*\xi)
+ \lambda_{\rho\chi}\rho^2(\chi^*\chi)
+ \bigl(\lambda_{\xi\sigma\chi\rho}\,\xi\sigma^*\chi\rho + \text{H.c.}\bigr).
\end{align}
Observe that the $\rho$ field can be assumed real without loss of generality. 

We are interested in a scenario where the fields $\phi$, $\sigma$, and $\rho$ develop VEVs ($v_\phi/\sqrt{2}$, $v_\sigma/\sqrt{2}$, and $v_\rho$, respectively), while the fields $\eta$, $\varphi$, $\xi$, and $\chi$ do not acquire any VEV, since the latter have non trivial charges under the preserved $\widetilde{\mathbb{Z}}_2 \otimes \mathbb{Z}_3$ symmetry.Thus, in the scalar potential, we take $-\mu_\phi^2$, $-\mu_\sigma^2$, and $-\mu_\rho^2$ as negative, while $\mu_{\eta}^2$, $\mu_{\varphi}^2$, $\mu_{\xi}^2$ and $\mu_{\chi}^2$ are taken as positive. We adopt a CP-conserving scenario, which forbids mixing between CP-even and CP-odd scalars. This, in turn, implies that the trilinear coupling $A_{\phi\eta\varphi}$ and all quartic terms are real. Further restrictions on the parameters arise from potential stability and unitarity, detailed in Appendix B of Ref.~\cite{Abada:2025ozu}. The scalar fields are defined as follows:
\begin{equation}
    \begin{array}{c@{\hspace{2cm}}c}
        \begin{aligned}
            \phi &= \begin{pmatrix}\phi^{+}\\[2mm]\frac{1}{\sqrt{2}}\Bigl(v_{\phi}+h+i\,\phi_Z\Bigr)\end{pmatrix}, \\[2mm]
            \sigma &= \frac{1}{\sqrt{2}}\Bigl(v_\sigma+\tilde{\sigma}+i\,\sigma_{Z'}\Bigr),\\[2mm]
            \chi &= \frac{1}{\sqrt{2}}\chi_R+i\, \frac{1}{\sqrt{2}}\, \chi_I, \\[2mm]
            \rho &= v_\rho+\tilde{\rho}, \\[2mm]
        \end{aligned}
        &
        \begin{aligned}
            \eta &= \begin{pmatrix}\frac{1}{\sqrt{2}}\Bigl(\eta^0_R+i\,\eta^0_I\Bigr)\\[2mm]\eta^{-}\end{pmatrix}, \\[2mm]
            \varphi &= \frac{1}{\sqrt{2}}\varphi_R+i\,\frac{1}{\sqrt{2}}\, \varphi_I, \\[2mm]
            \xi &= \frac{1}{\sqrt{2}}\xi_R+i\,\frac{1}{\sqrt{2}}\, \xi_I.
        \end{aligned}
    \end{array}
\end{equation}
where $v_\phi$, $v_\sigma$, and $v_\rho$ denote the VEVs responsible for breaking the electroweak symmetry, $U(1)'$, and $\mathbb{Z}_4$, respectively. The scalar remnants of SSB are $h$, $\tilde{\sigma}$, $\tilde{\rho}$, $\eta^0$, $\eta^{-}$, $\varphi$, $\xi$, and $\chi$. Moreover, $\phi^{\pm}$, $\phi_Z$, and $\sigma_{Z'}$ are Goldstone bosons corresponding to the longitudinal components of the gauge fields $W^\pm$, $Z$, and $Z'$, respectively. Minimizing the scalar potential by setting its derivatives with respect to the VEVs to zero yields the following conditions on the couplings defined in Eq.~\eqref{eq:pot}: 
\begin{align}
    2\lambda_{\phi} v_\phi^2 + \lambda_{\phi\sigma} v_\sigma^2 + 2\lambda_{\phi\rho} v_\rho^2 - 2\mu_{\phi}^2 &=0\, , \\
    \lambda_{\phi\sigma} v_\phi^2 + 2\lambda_{\rho\sigma} v_\rho^2 + 2\lambda_{\sigma} v_\sigma^2 - 2\mu_\sigma^2 &= 0\,, \\
    \lambda_{\phi\rho} v_\phi^2 + \lambda_{\rho\sigma} v_\sigma^2 + 4\lambda_{\rho} v_\rho^2 - 2\mu_\rho^2 &= 0\,.
\end{align}

After SSB there would be mixing among the scalars determined by the charges under $\mathbb{Z}_3$ that remain unbroken and the remnant $\widetilde{\mathbb{Z}}_2$, dividing the scalars into three sectors, as follows: $(h, \tilde{\sigma}, \tilde{\rho})$, $(\eta^0, \varphi)$, and $(\xi, \chi)$. Starting with $\widetilde{\mathbb{Z}}_2$-even and $\mathbb{Z}_3$-neutral, we have
\begin{equation}
    -\mathcal{L}_\text{mass}^\text{$\widetilde{\mathbb{Z}}_2$-even, $\mathbb{Z}_3$-neutral} = \frac12 
    \begin{pmatrix} 
        h & \tilde{\sigma} & \tilde{\rho} 
    \end{pmatrix}
    \begin{pmatrix}
        2 \lambda_{\phi} v_\phi^2 & \lambda_{\phi\sigma} v_\phi v_\sigma & 2 \lambda_{\phi\rho} v_\phi v_\rho \\
        \lambda_{\phi\sigma} v_\phi v_\sigma & 2 \lambda_{\sigma} v_\sigma^2 & 2 \lambda_{\rho\sigma} v_\sigma v_\rho \\
        2 \lambda_{\phi\rho} v_\phi v_\rho & 2 \lambda_{\rho\sigma} v_\sigma v_\rho & 8 \lambda_{\rho} v_\rho^2
    \end{pmatrix}
    \begin{pmatrix} 
        h \\
        \tilde{\sigma} \\
        \tilde{\rho} 
    \end{pmatrix}.
\end{equation}

The quartic couplings $\lambda_{\phi\sigma}$ and $\lambda_{\phi\rho}$ govern the extent of mixing between $h$ and the additional scalars $\tilde{\sigma}$ and $\tilde{\rho}$, influencing deviations from the properties of the SM Higgs boson, which are tightly constrained by LHC Higgs measurements~\cite{ATLAS:2022vkf, CMS:2022dwd, ParticleDataGroup:2026mpi}. To align with these observations, we consider the alignment limit where $\lambda_{\phi\sigma} = \lambda_{\phi\rho} = 0$, ensuring that $h$ closely mimics the SM Higgs. In this scenario, the masses of the eigenstates $\tilde{\sigma}'$ and $\tilde{\rho}'$ can be analytically determined, with the mixing defined as:
\begin{equation}
    \left(
    \begin{array}{c}
        \tilde{\sigma}' \\
        \tilde{\rho}'
    \end{array}
    \right) = \left(
    \begin{array}{cc}
        \cos\theta & -\sin\theta \\
        \sin\theta & \cos\theta
    \end{array}
    \right) \left(
    \begin{array}{c}
        \tilde{\sigma} \\
        \tilde{\rho}
    \end{array}
    \right),
\end{equation}
where the mass eigenvalues and mixing angle are given by:
\begin{align}
    m_{\tilde{\sigma}'}^2 &= \lambda_{\sigma}\, v_\sigma^2 + 4 \lambda_{\rho}\, v_\rho^2 + \sqrt{\left(\lambda_{\sigma}\, v_\sigma^2 - 4 \lambda_{\rho}\, v_\rho^2\right)^2 + \left(2 \lambda_{\rho\sigma}\, v_\rho\, v_\sigma\right)^2}\,, \\
    m_{\tilde{\rho}'}^2 &= \lambda_{\sigma}\, v_\sigma^2 + 4 \lambda_{\rho}\, v_\rho^2 - \sqrt{\left(\lambda_{\sigma}\, v_\sigma^2 - 4 \lambda_{\rho}\, v_\rho^2\right)^2 + \left(2 \lambda_{\rho\sigma}\, v_\rho\, v_\sigma\right)^2}\,, \\
    \tan 2\theta &= -\frac{2 \lambda_{\rho\sigma}\, v_\rho\, v_\sigma}{\lambda_{\sigma}\, v_\sigma^2 - 4 \lambda_{\rho}\, v_\rho^2}\,.
\end{align}

For the $\widetilde{\mathbb{Z}}_2$-even scalars charged under $\mathbb{Z}_3$, the potential induces mixing among the scalar fields for both the imaginary and real parts. The mass matrices for both real and imaginary components are presented compactly, differing only by the sign of the trilinear terms
\begin{align}
    &-\mathcal{L}_\text{mass}^{\widetilde{\mathbb{Z}}_2\text{-even},\,\mathbb{Z}_3\text{-charged}} = \nonumber\\
    &\frac12 (\eta_{R/I},\, \varphi_{R/I})
    \begin{pmatrix}
        \mu_\eta^2 + \frac12 \lambda_{\phi\eta} v_\phi^2 + \frac12 \lambda_{\sigma\eta} v_\sigma^2 + \lambda_{\rho\eta} v_\rho^2 & \pm \frac{1}{\sqrt{2}} A_{\phi\eta\varphi} v_\phi \\
        \pm \frac{1}{\sqrt{2}} A_{\phi\eta\varphi} v_\phi & \mu_\varphi^2 + \frac12 \lambda_{\phi\varphi} v_\phi^2 + \frac12 \lambda_{\sigma\varphi} v_\sigma^2 + \lambda_{\rho\varphi} v_\rho^2
    \end{pmatrix}
    \begin{pmatrix}
        \eta_{R/I} \\
        \varphi_{R/I}
    \end{pmatrix}
\end{align}
where $+$ applies to the real parts $(\eta_R, \varphi_R)$ and $-$ to the imaginary parts $(\eta_I, \varphi_I)$. Diagonalization proceeds through the following rotation
\begin{equation}
    \begin{pmatrix}
        \eta_{R/I} \\
        \varphi_{R/I}
    \end{pmatrix}
    = R_{S_{R/I}}
    \begin{pmatrix}
        S_{1\,R/I} \\
        S_{2\,R/I}
    \end{pmatrix} \quad \text{ with } \quad R_{S_{R/I}} = \left(
    \begin{array}{cc}
        \cos \theta_{S_{R/I}} & \sin \theta_{S_{R/I}} \\
        -\sin \theta_{S_{R/I}} & \cos \theta_{S_{R/I}}
    \end{array}
    \right), 
    \label{eq:R}
\end{equation}
with the mixing angle given by
\begin{equation}
    \tan 2 \theta_{S_{R/I}} = \frac{ \pm \sqrt{2}\, A_{\phi\eta\varphi}\, v_\phi }{ \left( \mu_\eta^2 + \frac12 \lambda_{\phi\eta} v_\phi^2 + \frac12 \lambda_{\sigma\eta} v_\sigma^2 + \lambda_{\rho\eta} v_\rho^2 \right) - \left( \mu_\varphi^2 + \frac12 \lambda_{\phi\varphi} v_\phi^2 + \frac12 \lambda_{\sigma\varphi} v_\sigma^2 + \lambda_{\rho\varphi} v_\rho^2 \right) }\,,
\end{equation}
and the eigenvalues as
\begin{align}
    m_{S_{1{R/I}}}^2 &= \frac12 \left[ m_{\eta}^2 + m_{\varphi}^2 + \sqrt{ \left(m_{\eta}^2 - m_{\varphi}^2\right)^2 + 2 A_{\phi\eta\varphi}^2\, v_\phi^2 } \right], \\
    m_{S_{2{R/I}}}^2 &= \frac12 \left[ m_{\eta}^2 + m_{\varphi}^2 - \sqrt{ \left(m_{\eta}^2 - m_{\varphi}^2\right)^2 + 2 A_{\phi\eta\varphi}^2\, v_\phi^2 } \right],
\end{align}
where $m_{\eta}^2 \equiv \mu_\eta^2 + \frac12 \lambda_{\phi\eta} v_\phi^2 + \frac12 \lambda_{\sigma\eta} v_\sigma^2 + \lambda_{\rho\eta} v_\rho^2$ and $m_{\varphi}^2 \equiv \mu_\varphi^2 + \frac12 \lambda_{\phi\varphi} v_\phi^2 + \frac12 \lambda_{\sigma\varphi} v_\sigma^2 + \lambda_{\rho\varphi} v_\rho^2$. Note that trilinear terms enter only off-diagonally and with opposite sign for real and imaginary components, this makes the masses degenerate and the mixing angle having opposite sign; that is, $\theta_{S_R} = -\theta_{S_I}$.

Similarly for the $\widetilde{\mathbb{Z}}_2$-odd scalars charged under $\mathbb{Z}_3$, the mixing reads
\begin{align}
    &\mathcal{L}_\text{mass}^{\widetilde{\mathbb{Z}}_2\text{-odd},\,\mathbb{Z}_3\text{-charged}} = \nonumber\\
    &\frac12 (\xi_{R/I},\, \chi_{R/I})
    \begin{pmatrix}
        \mu_\xi^2 + \frac12 \lambda_{\phi\xi} v_\phi^2 + \frac12 \lambda_{\sigma\xi} v_\sigma^2 + \lambda_{\rho\xi} v_\rho^2 & \pm \lambda_{\xi \sigma \chi \rho} v_\rho v_\sigma \\
        \pm \lambda_{\xi \sigma \chi \rho} v_\rho v_\sigma & \mu_\chi^2 + \frac12 \lambda_{\phi\chi} v_\phi^2 + \frac12 \lambda_{\sigma\chi} v_\sigma^2 + \lambda_{\rho\chi} v_\rho^2
    \end{pmatrix}
    \begin{pmatrix}
        \xi_{R/I} \\
        \chi_{R/I}
    \end{pmatrix},
\end{align}
diagonalized by
\begin{equation}
    \begin{pmatrix}
        \xi_{R/I} \\
        \chi_{R/I}
    \end{pmatrix}
    = \widetilde{R}_{S_{R/I}}
    \begin{pmatrix}
        S_{3\,R/I} \\
        S_{4\,R/I}
    \end{pmatrix} 
    \quad \text{with} \quad \widetilde{R}_{S_{R/I}} =
    \begin{pmatrix}
        \cos \gamma_{S_{R/I}} & \sin \gamma_{S_{R/I}} \\
        -\sin \gamma_{S_{R/I}} & \cos \gamma_{S_{R/I}}
    \end{pmatrix}.
    \label{eq:R_tilde}
\end{equation}
with mixing
\begin{equation}
    \tan 2 \gamma_{S_{R/I}} = \frac{ \pm 2 \lambda_{\xi \sigma \chi \rho} v_\rho v_\sigma }{ \left( \mu_\xi^2 + \frac12 \lambda_{\phi\xi} v_\phi^2 + \frac12 \lambda_{\sigma\xi} v_\sigma^2 + \lambda_{\rho\xi} v_\rho^2 \right) - \left( \mu_\chi^2 + \frac12 \lambda_{\phi\chi} v_\phi^2 + \frac12 \lambda_{\sigma\chi} v_\sigma^2 + \lambda_{\rho\chi} v_\rho^2 \right)}\,,
\end{equation}
and eigenvalues
\begin{align}
    m_{S_{3{R/I}}}^2 &= \frac12 \left[ m_{\xi}^2 + m_{\chi}^2 + \sqrt{ \left(m_{\xi}^2 - m_{\chi}^2\right)^2 + 4 \lambda_{\xi \sigma \chi \rho}^{2} v^2_\rho v^2_\sigma } \right], \\
    m_{S_{4{R/I}}}^2 &= \frac12 \left[ m_{\xi}^2 + m_{\chi}^2 - \sqrt{ \left(m_{\xi}^2 - m_{\chi}^2\right)^2 + 4 \lambda_{\xi \sigma \chi \rho}^{2} v^2_\rho v^2_\sigma} \right],
\end{align}
where $m_{\xi}^2 \equiv \mu_\xi^2 + \frac12 \lambda_{\phi\xi} v_\phi^2 + \frac12 \lambda_{\sigma\xi} v_\sigma^2 + \lambda_{\rho\xi} v_\rho^2$ and $m_{\chi}^2 \equiv \mu_\chi^2 + \frac12 \lambda_{\phi\chi} v_\phi^2 + \frac12 \lambda_{\sigma\chi} v_\sigma^2 + \lambda_{\rho\chi} v_\rho^2$.
As before, the masses will be degenerate between imaginary and real components and the mixing angle will have opposite sign ($\gamma_{S_R} = -\gamma_{S_I}$).

Lastly, the charged scalar $\eta^-$ does not mix and its mass is given by:
\begin{equation}\label{eq:m_eta}
    m_{\eta}^2 = \mu_\eta^2 + \frac12 \lambda_{\phi\eta}\, v_\phi^2 + \frac12 \lambda_{\sigma\eta}\, v_\sigma^2 + \lambda_{\rho\eta}\, v_\rho^2\,.
\end{equation}

\subsection[Neutrino oscillation data, \texorpdfstring{$0 \nu \beta \beta$}{0 nu beta beta} and cLFV observables]{Neutrino oscillation data, $\boldsymbol{0 \nu \beta \beta}$ and cLFV observables} \label{sec:clfv_oscillation}
In the present analysis, we will retain the constraints studied in Ref.~\cite{Abada:2025ozu}. In particular, all parameter points are required to reproduce the observed neutrino mass-squared differences and mixing angles within their $3\sigma$ allowed ranges. The scalar potential is additionally required to satisfy the stability and perturbative-unitarity conditions. Both neutrino mass orderings remain viable, although a larger allowed parameter region was found for NO. Together with the preference for NO indicated by the current global neutrino data~\cite{Esteban:2024eli, Esteban:2026phq}, this motivates us to focus primarily on NO in the following analysis. 

The model is consistent with the experimental bound on the effective Majorana mass parameter $m_{\beta \beta}$ for the neutrinoless double beta decay ($0\nu \beta \beta$). The model value for the effective Majorana mass parameter is $m_{\beta \beta} \simeq 3.7$~meV and is below the experimental current limit $m_{\beta\beta} \leq (28 - 122)$~meV set by the KamLAND-Zen half-life bound $T_{1/2}^{0\nu \beta \beta }(^{136}\text{Xe}) > 3.8 \times 10^{26}$~yr~\cite{KamLAND-Zen:2024eml}. For the effective electron anti-neutrino mass parameter $m_\beta$, the model gives a value of $m_\beta \simeq 7.9 \times 10^{-3}$~eV and is below the current experimental limit of $m_\beta < 0.45$~eV set by KATRIN~\cite{Schlosser:2025vla}. The model is also consistent with the cosmological observations of $\sum_i m_{\nu_i} < 0.12$~eV given by Planck collaboration~\cite{Planck:2018vyg}.

The same parameter points are also required to satisfy the current bounds on cLFV observables. The most relevant constraints arise from the muon sector. The MEG~II experiment currently imposes $\mathrm{Br}(\mu\to e\gamma)<1.5\times10^{-13}$ at $90\%$~C.L.~\cite{MEGII:2025gzr}, while the SINDRUM experiment constrains $\mathrm{Br}(\mu\to eee)< 1.0 \times 10^{-12}$~\cite{SINDRUM:1987nra}. For coherent $\mu-e$ conversion, the strongest current bound is provided by SINDRUM~II using a gold target, $\mathrm{CR}(\mu{\rm Au}\to e{\rm Au})< 7.0 \times 10^{-13}$~\cite{SINDRUMII:2006dvw}. The corresponding radiative cLFV $\tau$ decays provide complementary but weaker restrictions, with the strongest current limits given by $\mathrm{Br}(\tau \to \mu \gamma) < 4.2 \times 10^{-8}$ from Belle~\cite{Belle:2021ysv} and $\mathrm{Br}(\tau \to e \gamma) < 3.3 \times 10^{-8}$ from BaBar~\cite{BaBar:2009hkt}.

These observables receive contributions from both the heavy-neutrino sector and the charged component of the scalar doublet $\eta$. However, once the neutrino oscillation constraints are imposed, the active--sterile mixing required by the neutrino sector suppresses the heavy-neutrino contribution, such that the cLFV amplitudes are generally dominated by loops involving the virtual exchange of the Majorana neutral lepton $\Psi_R$ and the electrically charged component of the scalar doublet $\eta$.

\section{Dark matter}\label{Sec:Dark_matter}
The same symmetry structure responsible for the radiative realization of the linear and ISS mechanisms also provides a natural DM sector. The dark states can be divided into two independent sectors, summarized in Table~\ref{tab:remnant_dark_sectors_full}. The lightest state in each sector is stable and can therefore contribute to the present DM abundance. In sector~I, the DM candidate can be either the lightest state of the $(\eta,\, \varphi)$ scalar system or the lightest fermionic state $\Psi$, while in sector~II it can be the lightest state of the $(\xi,\, \chi)$ scalar system or the fermion $\Omega$. The model can therefore successfully accommodate both single-component and two-component DM scenarios. Throughout the section, we assume that the DM candidates were initially in thermal equilibrium with the SM plasma and that their present abundances are determined by the thermal freeze-out mechanism.
\begin{table}[t]
    \renewcommand{\arraystretch}{1.3}
    \centering
    \begin{tabular}{|c||c|}
        \hline
        {\bf Dark sector} & {\bf Fields} \\
        \hline\hline
        {\bf I} & $\Psi_L,\,\Psi_R,\,\varphi,\,\eta,\,\widetilde{\Psi}_R$ \\
        \hline
        {\bf II} & $\Omega_L,\,\Omega_R,\,\chi,\,\xi$ \\
        \hline
    \end{tabular}
    \caption{Classification of the remnant dark sectors after spontaneous symmetry breaking.}
    \label{tab:remnant_dark_sectors_full}
\end{table}

As already explored in Ref.~\cite{Abada:2025ozu} and summarized in Section~\ref{sec:clfv_oscillation}, the model can successfully accommodate neutrino oscillation data and satisfy constraints from flavor observables. The purpose of this section is to investigate whether it can additionally reproduce the measured DM relic abundance $\Omega h^2 \simeq 0.12$~\cite{Planck:2018vyg} while successfully complying with the constraints arising from DM direct detection. Given the large multidimensional parameter space, fitting both sets of observables simultaneously requires a dedicated strategy. We follow the approach developed in Ref.~\cite{Abada:2026ons}, which proceeds in two steps. First, we performed an initial multidimensional scan using the MultiNest algorithm~\cite{Feroz:2008xx, Feroz:2013hea} to identify regions of parameter space close to the observed DM relic abundance, using micrOMEGAs to compute the relic abundance at each point~\cite{Belanger:2001fz, Alguero:2023zol, Belanger:2026asz}. Once this initial scan is completed, we perform an importance analysis to determine which parameters have a significant impact on the DM relic abundance. Based on this analysis, we select the most relevant parameters and perform a second, more focused scan while keeping the parameters with a smaller impact fixed. Full details of the scan and the importance analysis are given in Appendix~\ref{app:numerical_scan}. Reducing the number of parameters varied in the DM scan leaves sufficient freedom in the remaining parameter space to reproduce the flavor observables and neutrino oscillation data. Therefore, for each point shown in the remainder of this section, the neutrino oscillation and flavor constraints can be simultaneously satisfied.

\begin{figure}[t!]
    \centering
    \includegraphics[width=0.8\textwidth]{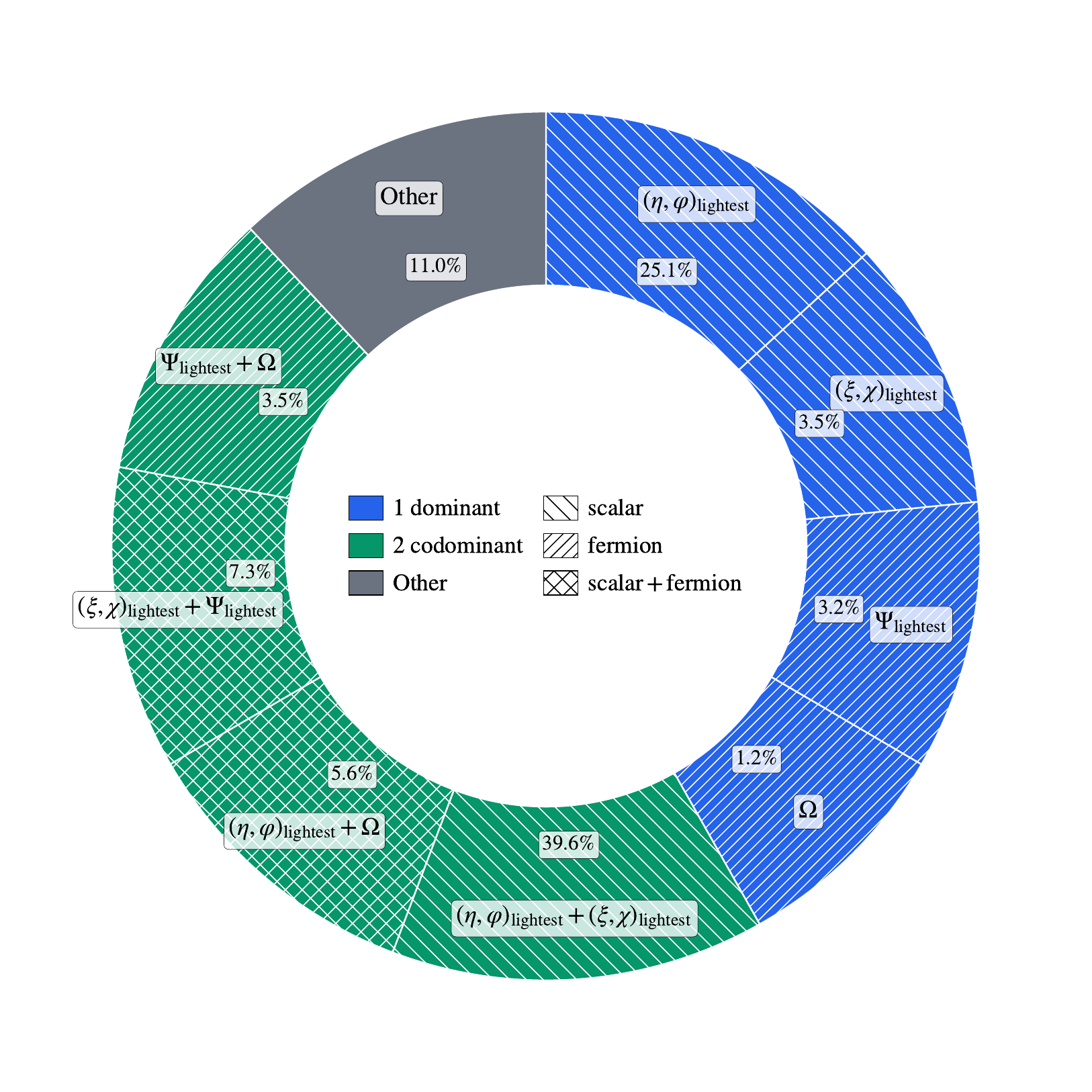}
    \caption{Relative composition of the points fitting the whole observed DM relic density, classified according to their DM candidate content. Each slice represents the fraction of scan points corresponding to a given DM configuration. A single-component domination scenario is defined as one in which a single DM candidate contributes at least $95\%$ of the total relic abundance. A co-dominating scenario is defined as one in which all DM components present contribute at least $10\%$ of the total relic abundance. Points not satisfying these criteria are grouped into the category \textit{other}.}
    \label{Fig:pie_plot}
\end{figure}
The relative occurrence of these possibilities among the points that reproduce the observed relic abundance is shown in Fig.~\ref{Fig:pie_plot}. We classify a point as single-component dominated whenever one state accounts for at least $95\%$ of $\Omega_{\rm tot}h^2$, while in a co-dominant configuration both stable components contribute at least $10\%$. The most common configuration in our scan is the scalar--scalar co-dominant scenario, $(\eta,\varphi)_{\rm lightest}+(\xi,\chi)_{\rm lightest}$, which accounts for about $40\%$ of the viable points. Scalar domination by the lightest state of the $(\eta,\, \varphi)$ sector is also frequent, accounting for roughly one quarter of the viable sample. The remaining points include scalar--fermion, fermion--fermion, and single-component configurations.

\subsection{Scalar-scalar scenarios}
We first consider the scenario in which the DM abundance is shared between two neutral scalar states, one from the $(\eta,\, \varphi)$ sector and the other from the $(\xi,\, \chi)$ sector. Although both components interact with the SM through the Higgs portal, their gauge interactions are different. For the first sector, a sizable $\eta$ admixture opens additional annihilation channels into electroweak gauge bosons, while a predominantly $\varphi$-like state interacts mainly through scalar exchange. In contrast, the second sector contains electroweak singlets charged under the extra $U(1)'$ symmetry and therefore also admits $Z'$-mediated processes.

The operators directly coupling the neutral dark scalars to the SM Higgs doublet are
\begin{equation}
    V \supset \lambda_{\phi\eta}\, (\phi^\dagger\, \phi)\, (\eta^\dagger\, \eta) + \lambda'_{\phi \eta}\, (\phi\, \eta)\, (\eta^\dagger\, \phi^\dagger) + (\phi^\dagger\, \phi) \left[\lambda_{\phi \varphi}\, |\varphi|^2 + \lambda_{\phi \xi}\, |\xi|^2 + \lambda_{\phi \chi}\, |\chi|^2\right].
\end{equation}
After electroweak symmetry breaking, these terms generate both trilinear $h\, S_i\, S_j$ and quartic $h\, h\, S_i\, S_j$ interactions in the scalar mass basis. They mediate annihilation into SM fermion pairs and electroweak gauge bosons through $s$-channel Higgs exchange, as well as annihilation into Higgs pairs through contact and scalar-exchange diagrams. The effective couplings of the mass eigenstates are weighted by their doublet and singlet admixtures. In particular, the trilinear operator $A_{\phi\eta\varphi}\, \phi\, \eta\, \varphi + \mathrm{H.c.}$ induces mixing between the neutral components of $\eta$ and $\varphi$ after symmetry breaking, thus affecting both their masses and their couplings to the Higgs boson. Additional exchange of CP-even scalars associated with $\sigma$ and $\rho$ can contribute whenever the corresponding mixings and portal couplings are appreciable.

\begin{figure}[tbp]
    \centering
    \includegraphics[width=\linewidth]{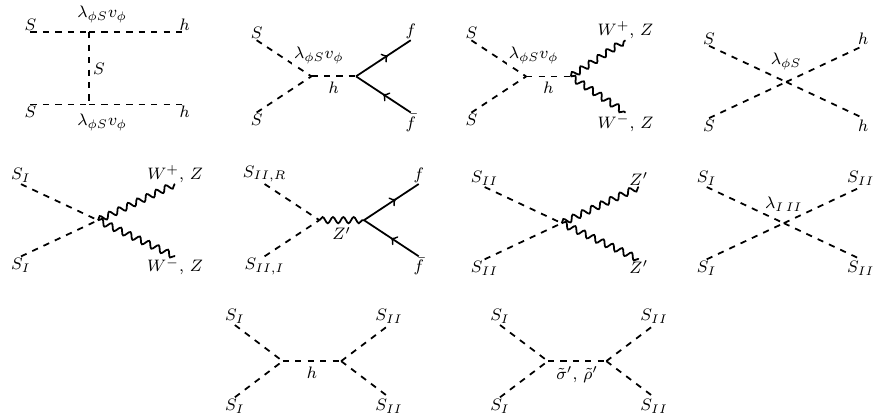}
   \caption{Dominant annihilation and conversion diagrams of scalar DM candidates. Here $S$ denotes a neutral scalar DM mass eigenstate, while $S_I$ and $S_{II}$ correspond to scalar states belonging to the $(\eta,\, \varphi)$ and $(\xi,\, \chi)$ sectors, respectively. }
\label{fig:dm_scalar_diagrams}
\end{figure}

The two sectors also have distinct gauge interactions. Since $\eta$ transforms as a $SU(2)_L$ doublet, its kinetic term $(D_\mu\eta)^\dagger (D^\mu\eta)$ generates couplings to $W^\pm$ and $Z$. Consequently, an $\eta$-like $S_I$ can efficiently annihilate into electroweak gauge bosons through four-point vertices and the exchange of other inert scalars, including charged-scalar exchange in the $W^+W^-$ channel. By contrast, $\xi$ and $\chi$ are electroweak singlets but carry $U(1)'$ charges $Q_\xi = -1$ and $Q_\chi = 3$. Their kinetic terms, $|D_\mu\xi|^2+|D_\mu\chi|^2$, therefore, generate interactions with the additional gauge boson $Z'$. These allow, when kinematically accessible, annihilation into $Z'Z'$ and $Z'$-mediated annihilation into SM fermions. Finally, the mixed quartic operators
\begin{equation}
    V \supset \lambda_{\eta\xi}\, |\eta|^2|\, \xi|^2 + \lambda_{\eta\chi}\, |\eta|^2\, |\chi|^2 + \lambda_{\varphi\xi}\, |\varphi|^2\, |\xi|^2 + \lambda_{\varphi \chi}\, |\varphi|^2\, |\chi|^2
\end{equation}
induce interactions of the form $S_I\, S_I\ S_{II}\, S_{II}$ in the mass basis. Where permitted by the spectrum, pair-conversion reactions between the two sectors can redistribute their abundances while conserving the total number of dark particles in each conversion event. The principal classes of diagrams for scalar DM are summarized in Fig.~\ref{fig:dm_scalar_diagrams}.

\begin{figure}[t!]
    \centering
    \begin{subfigure}[t]{0.48\textwidth}
        \centering
        \includegraphics[width=\linewidth]{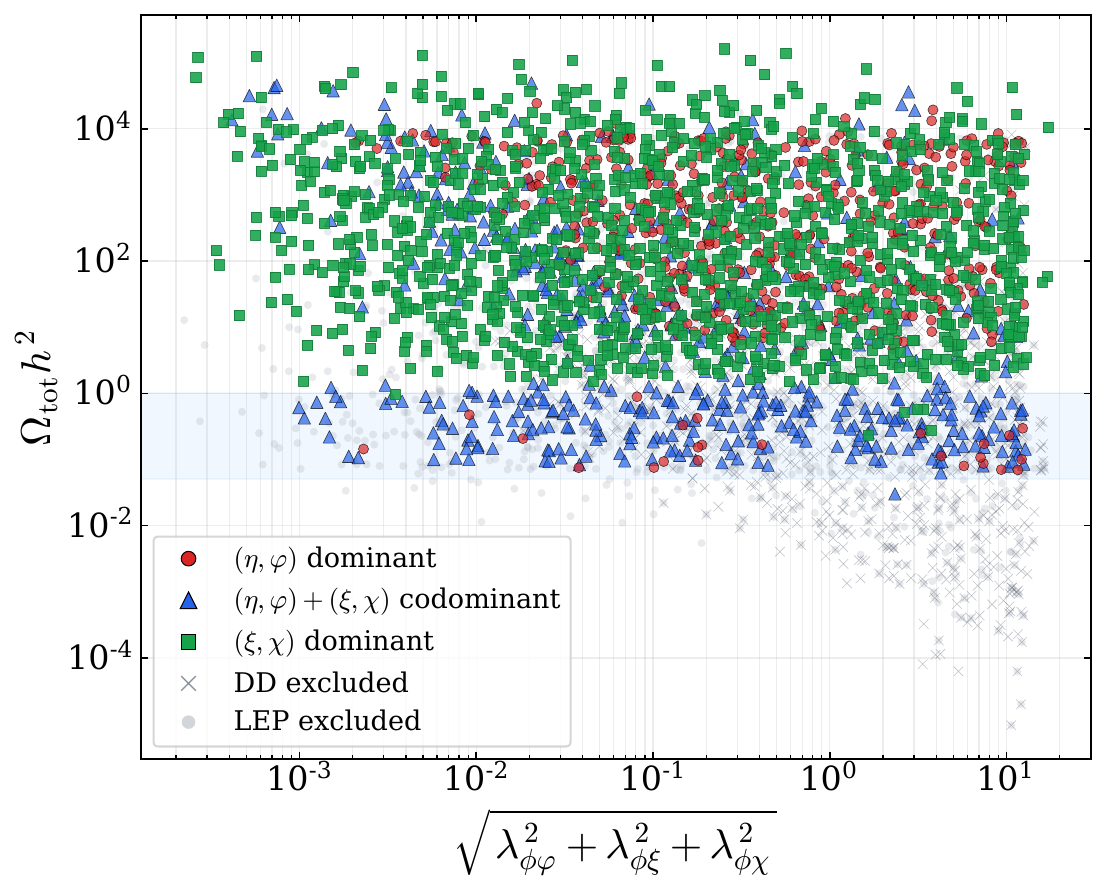}
        \label{fig:varphi_domination_portal_omega}
    \end{subfigure}
    \hfill
    \begin{subfigure}[t]{0.48\textwidth}
        \centering
        \includegraphics[width=\linewidth]{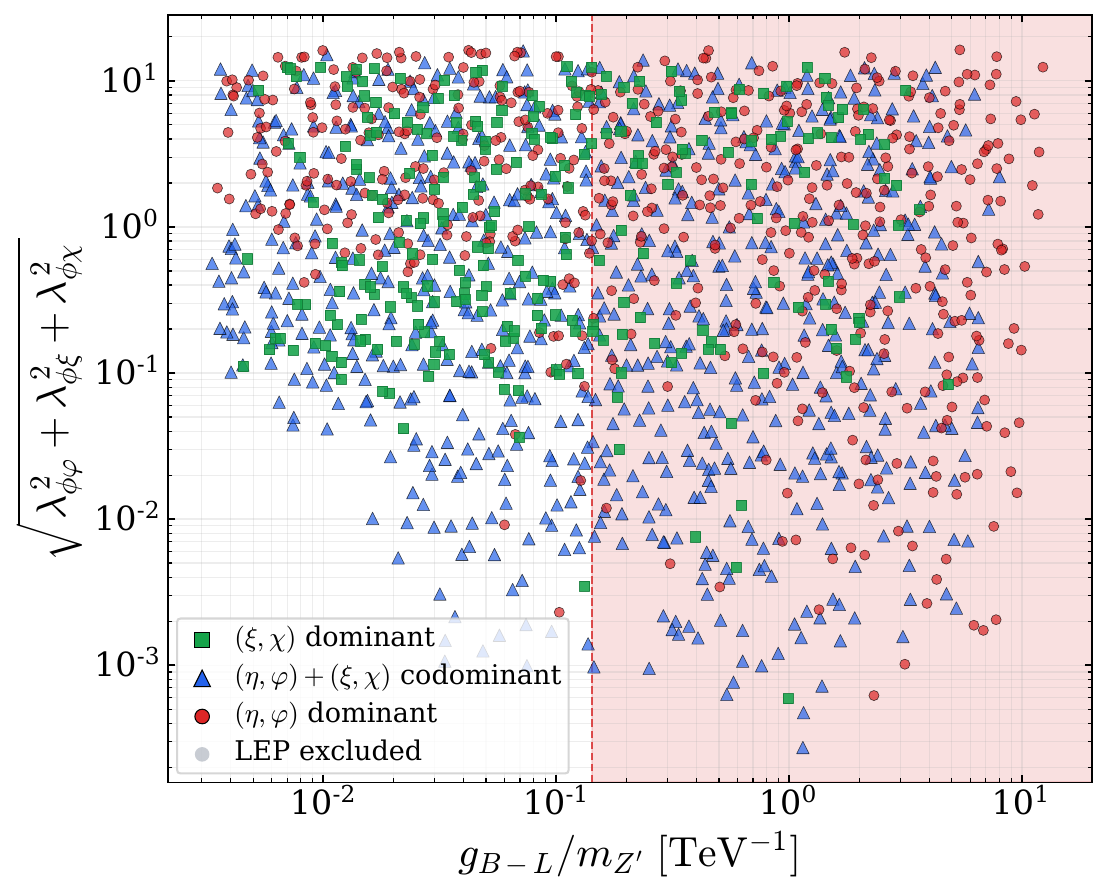}
        \label{fig:varphi_domination_gmz_portal}
    \end{subfigure}
    \caption{Scalar--scalar scenario. We show the interplay between the effective Higgs-portal coupling $\sqrt{\lambda_{\phi\varphi}^2+\lambda_{\phi\xi}^2 + \lambda_{\phi\chi}^2}$, the effective gauge-interaction strength $g_{B-L}/m_{Z'}$, and the total DM relic abundance $\Omega_{\rm tot}h^2$. In the left panel, we show $\Omega_{\rm tot}h^2$ as a function of the effective Higgs-portal coupling, while in the right panel we show the correlation between the effective Higgs-portal coupling and $g_{B-L}/m_{Z'}$. The different markers correspond to $(\eta,\, \varphi)$-dominated, $(\xi,\, \chi)$-dominated, and scalar--scalar co-dominant scenarios. Gray crosses denote points excluded by direct-detection constraints, while gray circles and the red shaded region indicate the parameter space excluded by LEP.}
    \label{fig:varphi_domination}
\end{figure}

The relic abundance is determined by the interplay of several annihilation and conversion processes, whose relative importance depends on the scalar masses and couplings. Figure~\ref{fig:varphi_domination} illustrates this behavior as a function of the combination of portal couplings $\sqrt{\lambda_{\phi\varphi}^2 + \lambda_{\phi\xi}^2 + \lambda_{\phi\chi}^2}$. The broad spread in $\Omega_{\rm tot}h^2$ reflects the contributions of additional processes, including gauge-mediated annihilations, scalar exchanges, and inter-sector conversions. In the sampled parameter space, $(\eta,\, \varphi)$-dominated solutions are more prevalent at larger portal couplings, whereas co-dominant configurations extend to smaller values. Solutions dominated by $(\xi,\, \chi)$ can also produce relatively large relic abundances, reflecting a less efficient depletion.

Direct detection provides a complementary constraint on these interactions. The scalar operators above induce spin-independent scattering on nuclei through exchange of the SM-like Higgs boson, with an amplitude determined by the corresponding trilinear $h\, S_i\, S_i$ coupling. For a two-component relic, the contribution of each candidate to the predicted event rate must be weighted by its fractional local density, conventionally approximated by $\Omega_i/\Omega_{\rm tot}$. We apply the limits from LZ~\cite{LZ:2024zvo}; the excluded scan points are indicated by gray crosses. 

The right panel of Fig.~\ref{fig:varphi_domination} displays the correlation with $g_{B-L}/m_{Z'}$, which characterizes the strength of the extra gauge interaction relative to the mediator mass. Increasing this ratio can enhance processes mediated by $Z'$ in the $(\xi,\chi)$ sector, although the efficiency depends on dark scalar masses, accessible final states, and possible resonant or threshold effects; the ratio alone does not determine the rate of annihilations. The large-coupling region is further restricted by the representative LEP bound $m_{Z'}/g_{B-L} > 7$~TeV, obtained from precision measurements of $e^+ e^- \to \ell^+ \ell^-$~\cite{LEP:2004xhf, Carena:2004xs, Das:2021esm}.

\subsection{Scalar-fermion scenarios}
We now consider two-component DM configurations consisting of the lightest scalar state $S_{II}$ from the $(\xi,\, \chi)$ sector and the lightest fermionic state $\Psi$ from the other dark sector. Their relic abundances are determined by several complementary processes. Both candidates couple to the new $U(1)'$ gauge boson, while $\Psi$ also annihilates through Yukawa interactions and $S_{II}$ through the scalar potential. In addition, Yukawa interactions linking the two dark sectors can generate pair-conversion reactions and affect their relative relic fractions.

\begin{figure}[tbp]
    \centering
    \includegraphics[width=\linewidth]{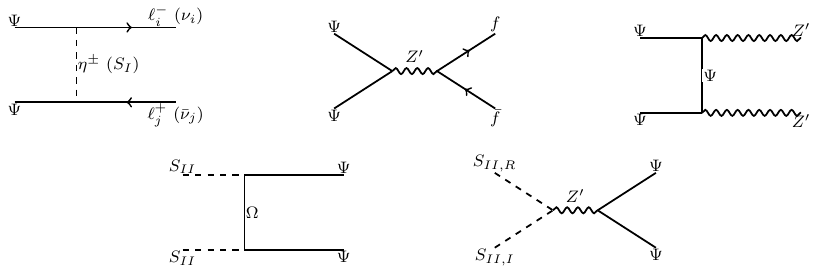}
    \caption{Representative annihilation and conversion channels of fermionic DM $\Psi$. We follow the same notation as in Fig.~\ref{fig:dm_scalar_diagrams} for the scalar DM.}
\label{fig:dm_fermion_diagrams}
\end{figure}

The relevant terms of the Yukawa Lagrangian in Eq.~\eqref{eq:Yukawa_lagrangian} are
\begin{equation}
    -\mathcal L_Y^{(\nu)} \supset (y_\Psi)_{i1}\, \overline{l_{iL}}\, \eta\, \Psi_R + y_\Omega\, \overline{\Omega_L}\, \xi\, \Psi_R + z_\Omega\, \overline{\Psi_L}\, \chi\, \Omega_R +\mathrm{H.c.}\,.
\end{equation}
The first operator induces $\Psi\Psi\to\ell_i^-\ell_j^+$ through $t$- and $u$-channel exchange of $\eta^\pm$, and the corresponding neutrino final states through the neutral $\eta$ components, mixed with $\varphi$ in the scalar mass basis. The last two operators connect $\Psi$ to $\Omega$ and the $(\xi,\chi)$ fields. They can mediate $\Psi\Psi\leftrightarrow S_{II}S_{II}$ through fermion exchange. These channels therefore provide a possible link between the two freeze-out populations beyond their independent annihilations into visible particles. The $U(1)'$ gauge interactions follow from the covariant kinetic terms of $\Psi_{L,R}$, $\xi$, and $\chi$. They generate $Z'$-mediated annihilation of $\Psi$ into SM fermion pairs and, if kinematically allowed, into $Z'Z'$ pairs. For $S_{II}$, the same gauge interaction gives rise to annihilation into $Z'Z'$ and to $Z'$-mediated annihilation.   Representative annihilation and conversion topologies are collected in Fig.~\ref{fig:dm_fermion_diagrams}.

\begin{figure}[t!]
    \centering
    \begin{subfigure}[t]{0.49\textwidth}
        \centering
        \includegraphics[width=\linewidth]
        {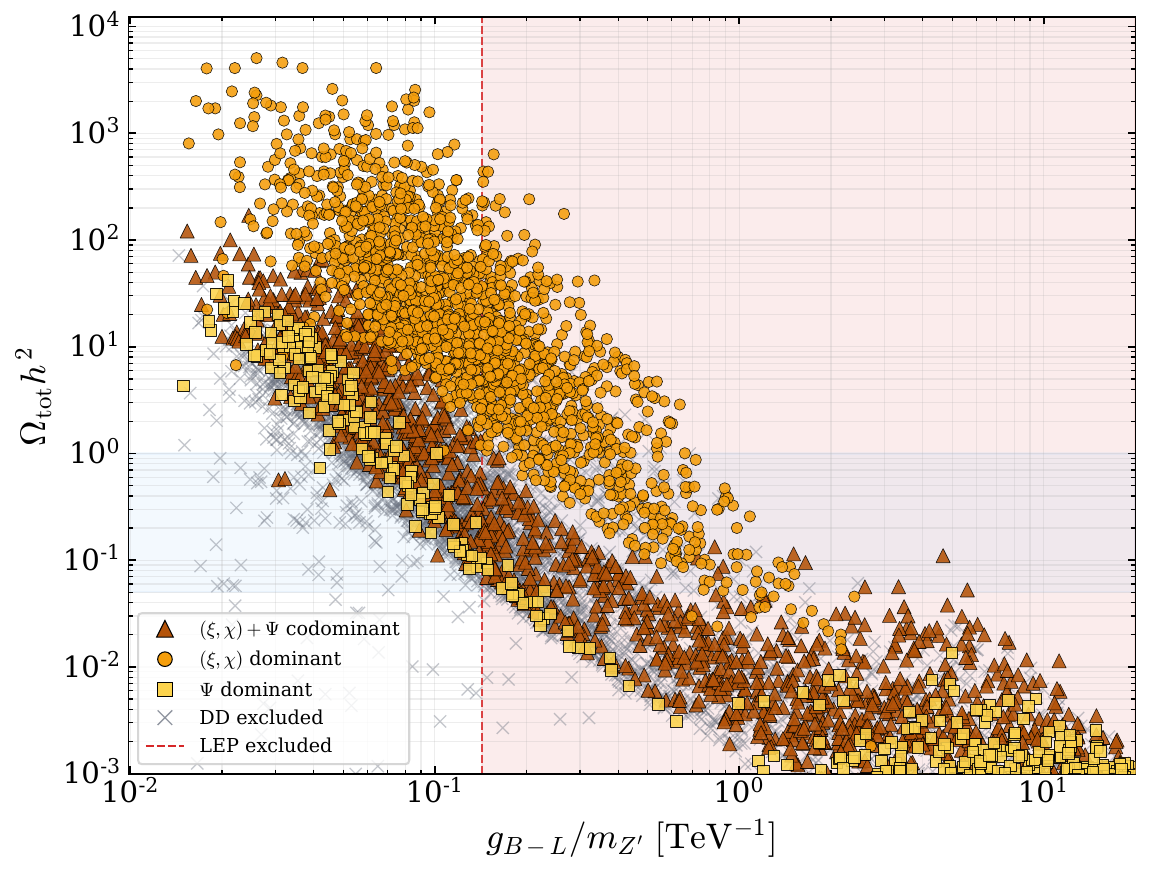}
    \end{subfigure}
    \begin{subfigure}[t]{0.49\textwidth}
        \centering
        \includegraphics[width=\linewidth]
        {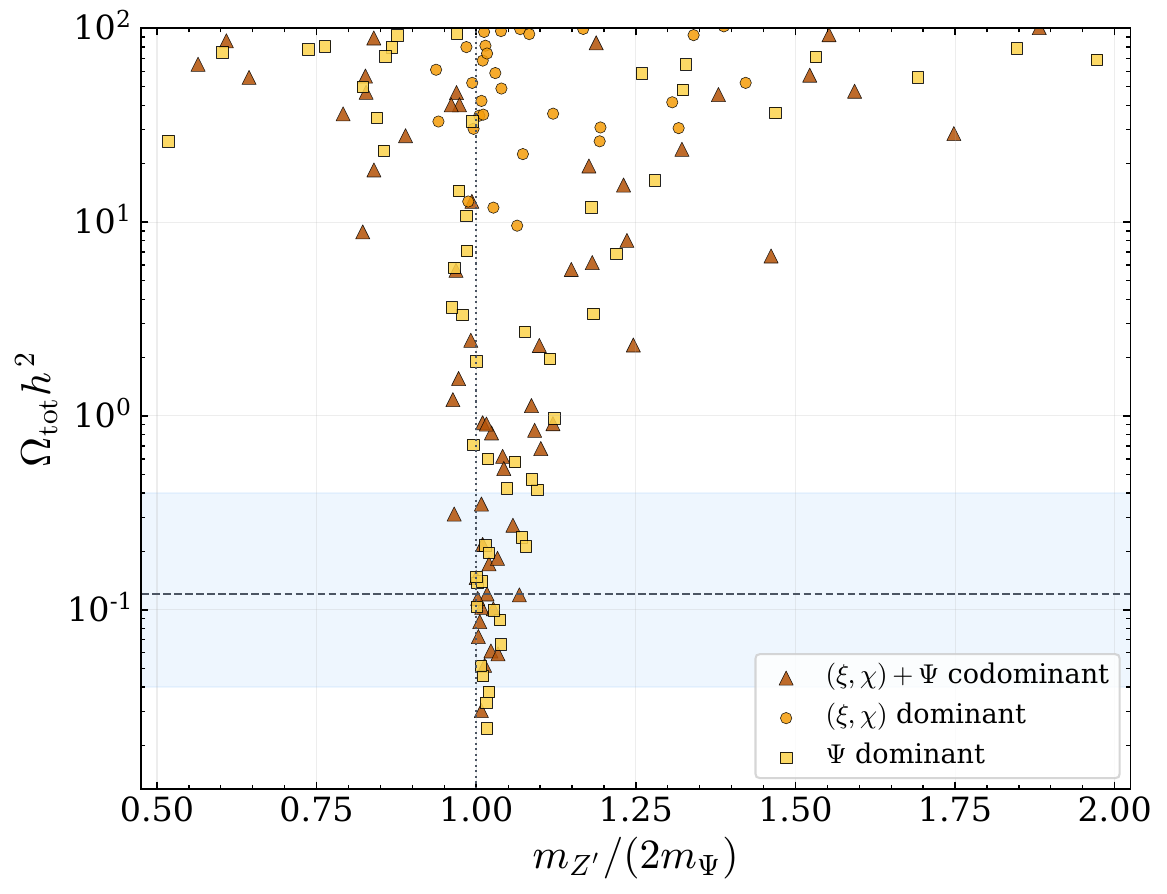}
    \end{subfigure}
    \caption{Scalar--fermion scenario. We show the total DM relic abundance $\Omega_{\rm tot}h^2$ as a function of the effective gauge-interaction strength $g_{B-L}/m_{Z'}$ (left panel) and of the mass ratio $m_{Z'}/(2m_\Psi)$ (right panel). The different markers correspond to $(\xi,\chi)$-dominated, $\Psi$-dominated, and scalar--fermion co-dominant scenarios. In the left panel, gray crosses denote points excluded by direct-detection constraints, while the vertical dashed line and the red shaded region indicate the parameter space excluded by LEP. In the right panel, the vertical dotted line indicates the $Z'$ resonance condition, $m_{Z'} = 2m_\Psi$.}
    \label{Fig:scalar_fermion}
\end{figure}
Unlike the scalar--scalar case, both components now originate from fields charged under $U(1)'$. Therefore, the $Z'$ interaction can directly contribute to the depletion of both relic populations. The left panel of Fig.~\ref{Fig:scalar_fermion} shows a pronounced decrease in the total relic abundance as $g_{B-L}/m_{Z'}$ increases. For small values, the gauge interaction is weak and many points overproduce DM. Stronger gauge interactions enhance annihilation, allowing the abundance to approach the observed value and, eventually, to fall below it. The composition of the relic density provides further information. The points dominated by scalars generally occupy the upper part of the distribution, whereas the configurations dominated by $\Psi$ and co-dominant extend to smaller total abundances at comparable values of $g_{B-L}/m_{Z'}$. The ratio $g_{B-L}/m_{Z'}$ is constrained by the bound $m_{Z'}/g_{B-L} > 7~\text{TeV}$, derived from LEP I/II measurements of $e^{+}e^{-}\rightarrow \ell^{+}\ell^{-}$~\cite{LEP:2004xhf, Carena:2004xs, Das:2021esm}. A substantial part of the population approaching or falling below the observed abundance lies on the excluded side of this boundary. In particular, among the scanned points that reproduce the observed relic abundance, those dominated by $(\xi,\chi)$ are ruled out by LEP constraints.
To understand why the $\Psi$-dominated and co-dominant configurations can reproduce the observed DM relic abundance in the region allowed by LEP, it is important to note that the ratio $g_{B-L}/m_{Z'}$ alone does not fully characterize the efficiency of the gauge-mediated annihilation processes. In particular, when the mass of the gauge boson is close to twice the mass of the fermionic DM candidate, $m_{Z'}\simeq 2m_\Psi$, the annihilation of $\Psi$ into SM fermions through the $s$-channel exchange of the $Z'$ becomes resonantly enhanced. This provides a mechanism to efficiently deplete the fermionic relic abundance without necessarily increasing the effective gauge-interaction strength constrained by LEP. This effect is illustrated in the right panel of Fig.~\ref{Fig:scalar_fermion}, where we show the total DM relic abundance as a function of the mass ratio $m_{Z'}/(2m_\Psi)$. We observe that the points reproducing the measured relic abundance are concentrated around the resonance, while away from this region most configurations lead to an overproduction of DM.

\section{Leptogenesis} \label{Sec:leptogenesis}
We now turn to the generation of the BAU through the CP-violating decays of the heavy pseudo-Dirac neutrino pair $N^\pm$ introduced in Section~\ref{sec:fermionic_masses}. The smallness of the LNV parameters $\varepsilon$ and $\mu$ makes this framework particularly appealing for low-scale leptogenesis. The evolution of the heavy-neutrino abundance and of the $B-L$ asymmetry is described by the following set of Boltzmann equations:
\begin{align}
    \frac{dN_{N^\pm}}{dz} &= - \left[D(z)+S(z)\right] \left(N_{N^\pm}-N_{N^\pm}^{\rm eq}\right), \label{eq:BE_N} \\
    \frac{dN_{B-L}}{dz} &= - \epsilon_\pm D(z) \left(N_{N^\pm}-N_{N^\pm}^{\rm eq}\right) - W(z)N_{B-L}, \label{eq:BE_BL}
\end{align}
where $z \equiv M_N/T$, $N_X \equiv n_X/n_\gamma$, and $N_{N^\pm}$ accounts for the total abundance of the two heavy neutrinos. Here, $D(z)$, $S(z)$ and $W(z)$ denote the effective decay, $Z'$-mediated scattering and washout coefficients, respectively, while $\epsilon_\pm(z)$ is the effective CP asymmetry of the pseudo-Dirac pair. For each heavy mass eigenstate $N^\pm$, the flavor-summed decay asymmetry is defined as
\begin{equation}
    \epsilon_{\pm} = \frac{\displaystyle\sum_{\alpha=e,\mu,\tau} \left[ \Gamma(N^\pm\to\ell_\alpha\phi) -\Gamma(N^\pm\to\bar{\ell}_\alpha\phi^\dagger) \right] }{ \displaystyle\sum_{\alpha=e,\mu,\tau} \left[ \Gamma(N^\pm\to\ell_\alpha\phi) + \Gamma(N^\pm\to\bar{\ell}_\alpha\phi^\dagger) \right] },
    \label{eq:CP_asymmetry_definition}
\end{equation}
Following Refs.~\cite{Garbrecht:2014aga, Dev:2017wwc}, the effective CP asymmetry of the pseudo-Dirac pair entering Eq.~\eqref{eq:BE_BL} can be written, in the limit of nearly equal decay widths, as
\begin{equation}
    \epsilon_\pm = -\frac{ \Delta M\,\operatorname{Im}[\Gamma_{-+}^2] }{ 2\overline{\Gamma} \left[ \overline{\Gamma}^{\,2}+(\Delta M)^2 - (\operatorname{Re}\Gamma_{-+})^2 \right]},
    \label{eq:CP_asymmetry_effective}
\end{equation}
where
\begin{equation}
    \Gamma_\pm = \frac{M_N}{8\pi}\, y_{N^\pm}^\dagger\, y_{N^\pm}\,, \qquad \Gamma_{-+} = \frac{M_N}{8\pi}\, y_{N^-}^\dagger\, y_{N^+}\,, \qquad \overline{\Gamma} = \frac{\Gamma_- + \Gamma_+}{2}\,.
    \label{eq:lepto_widths}
\end{equation}
The Yukawa couplings $y_{N^\pm}$ and the mass splitting $\Delta M$ are given in Eqs.~\eqref{eq:lepto_yukawa} and~\eqref{eq:heavy_mass_splitting}, respectively. In this approximation, we evolve the total $B-L$ asymmetry assuming approximately equal asymmetries in the three lepton flavors. The explicit expressions for the decay, scattering and washout coefficients entering the Boltzmann equations are collected in Appendix~\ref{app:leptogenesis_rates}.

In general, the entries of the neutrino mass matrix in Eq.~\eqref{eq:Mnufull} can be complex. Note that five of the eight phases entering the effective neutrino mass matrix can be absorbed by field redefinitions, leaving three physical phases. We therefore choose $M$, $\mu$ and the components of $m_D$ to be real, such that the remaining CP-violating phases are encoded in the linear seesaw contribution,
\begin{equation}
    \varepsilon_i=|\varepsilon_i|\, e^{i\varphi_i}\, , \qquad \varphi_i\in[0,2\pi).
    \label{eq:CP_phases}
\end{equation}
These phases can originate from complex Yukawa couplings $(y_\Psi)_{i1}$ entering the radiative generation of the linear seesaw contribution, see Eq.~\eqref{Eq:epsilonterm}.

The $B-L$ asymmetry generated through the CP-violating decays of heavy neutrinos is partially converted into a baryon asymmetry through electroweak sphaleron processes. Assuming instantaneous sphaleron freeze-out at $T_{\rm sph} = 131.7~{\rm GeV}$~\cite{DOnofrio:2014rug}, the baryon asymmetry normalized to the entropy density, $Y_{\Delta B}\equiv(n_B-n_{\bar B})/s$, is given by
\begin{equation}
    Y_{\Delta B} = \frac{28}{79}\, \frac{45\zeta(3)}{\pi^4\, g_{*s}(T_{\rm sph})}\, N_{B-L}(z_{\rm sph})\,, \qquad z_{\rm sph} \equiv \frac{M_N}{T_{\rm sph}}\,,
    \label{eq:baryon_asymmetry}
\end{equation}
where we have assumed the SM sphaleron conversion factor and $g_{*s}$ denotes the effective number of relativistic degrees of freedom contributing to the entropy density, for which we take the SM value $g_{*s} = 106.75$. The observed baryon asymmetry is
\begin{equation}
    Y_{\Delta B}^{\rm obs} = (8.69 \pm 0.06) \times 10^{-11},
    \label{eq:BAU_observed}
\end{equation}
as inferred from cosmological observations~\cite{Planck:2018vyg}.

Two competing effects are particularly relevant for leptogenesis in our framework. On the one hand, the approximate conservation of the lepton number suppresses the LNV washout processes but also suppresses the CP source in the limit of vanishing mass splitting and LNV Yukawa couplings. The resulting baryon asymmetry is therefore determined by the interplay between the generation and washout of the lepton asymmetry. On the other hand, $Z'$-mediated interactions tend to maintain heavy neutrinos in thermal equilibrium, reducing the departure from equilibrium required for successful leptogenesis.

To quantify the suppression of inverse decays, we define
the effective washout parameter
\begin{equation}
    K_W = \frac23\, K\, \left[1 - \frac{(\operatorname{Im}\Gamma_{-+})^2}{\overline{\Gamma}^{\,2} + (\Delta M)^2}\right], \qquad K = \frac{\overline{\Gamma}}{H(T=M_N)}\,.
    \label{eq:KW_definition}
\end{equation}

\begin{figure}[!htbp]
    \centering
    \includegraphics[width=0.495\textwidth]{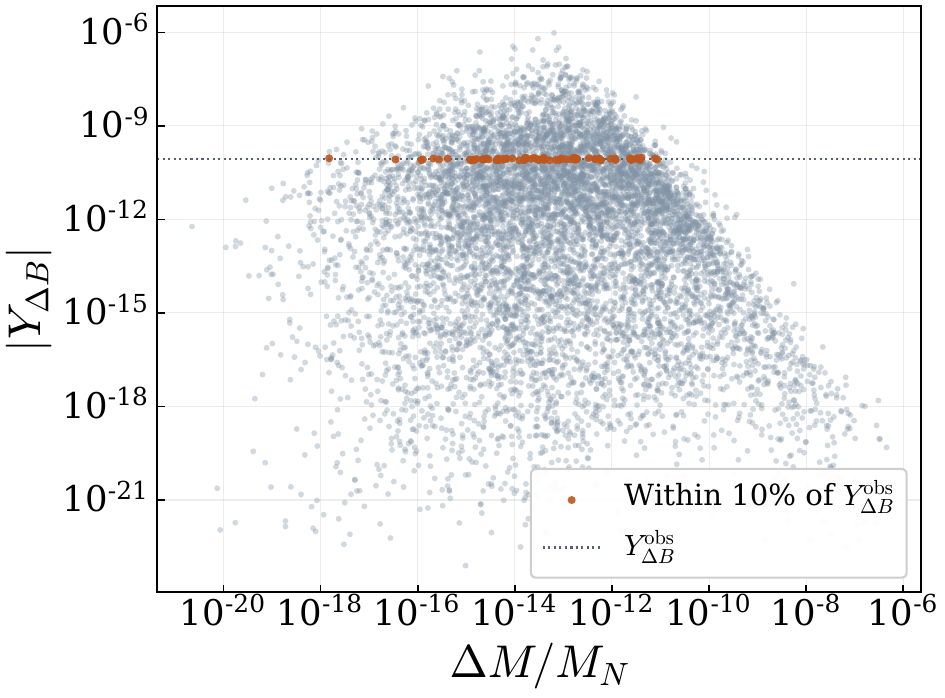} \hfill \includegraphics[width=0.495\textwidth]{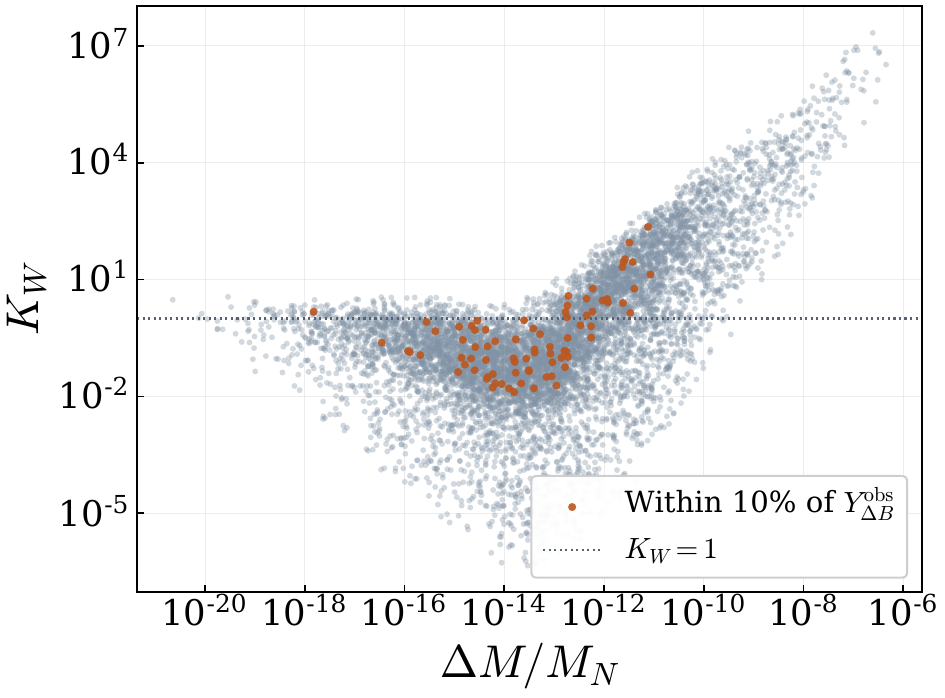}
    \caption{Baryon asymmetry $Y_{\Delta B}$ (left) and inverse-decay washout parameter $K_W$ (right) as functions of the relative heavy-neutrino mass splitting $\Delta M/M_N$. The same points are shown in both panels. They satisfy the neutrino oscillation, cLFV and LEP constraints, with no cuts on the DM relic abundance or direct detection. The dotted lines indicate the observed baryon asymmetry and $K_W=1$, respectively.}
    \label{fig:leptogenesis_splitting_no_dm}
\end{figure}

In the lepton-number-conserving limit, the interference between the two states suppresses $K_W$ even when $K$ is large. Figure~\ref{fig:leptogenesis_splitting_no_dm} shows the results of the NO scan before imposing the DM requirements. We retain points satisfying the neutrino oscillation, cLFV and LEP constraints. The observed value can be obtained over several orders of magnitude in $\Delta M/M_N$. At small splitting the effective CP asymmetry is suppressed by the factor of $\Delta M$ in Eq.~\eqref{eq:CP_asymmetry_effective}. Towards larger $\Delta M/M_N$, the baryon asymmetry decreases as the inverse-decay washout becomes more efficient.

\section{Interplay between leptogenesis and dark matter}
\label{sec:leptogenesis_and_dm}
So far, we have analyzed the conditions for successful leptogenesis without imposing any requirements on the DM relic abundance. In the following, we investigate whether the observed baryon asymmetry can be accommodated simultaneously with the DM requirements for the scalar--scalar and scalar--fermion scenarios discussed in Section~\ref{Sec:Dark_matter}. As already suggested by the parameter-importance analysis presented in Fig.~\ref{Fig:shap_importance} of Appendix~\ref{app:numerical_scan}, most of the parameters governing the DM relic abundance have little impact on leptogenesis, and vice versa. A notable exception is the additional gauge interaction associated with the $Z'$ boson, the gauge coupling $g_{B-L}$ and the mediator mass $m_{Z'}$. Since $Z'$-mediated annihilations can efficiently deplete the DM abundance, and also tend to keep the heavy neutrinos close to thermal equilibrium, thereby suppressing the generation of the baryon asymmetry. This potentially leads to a tension between the requirements of successful leptogenesis and DM freeze-out.

\begin{figure}[t!]
    \centering
    \includegraphics[width=\textwidth]{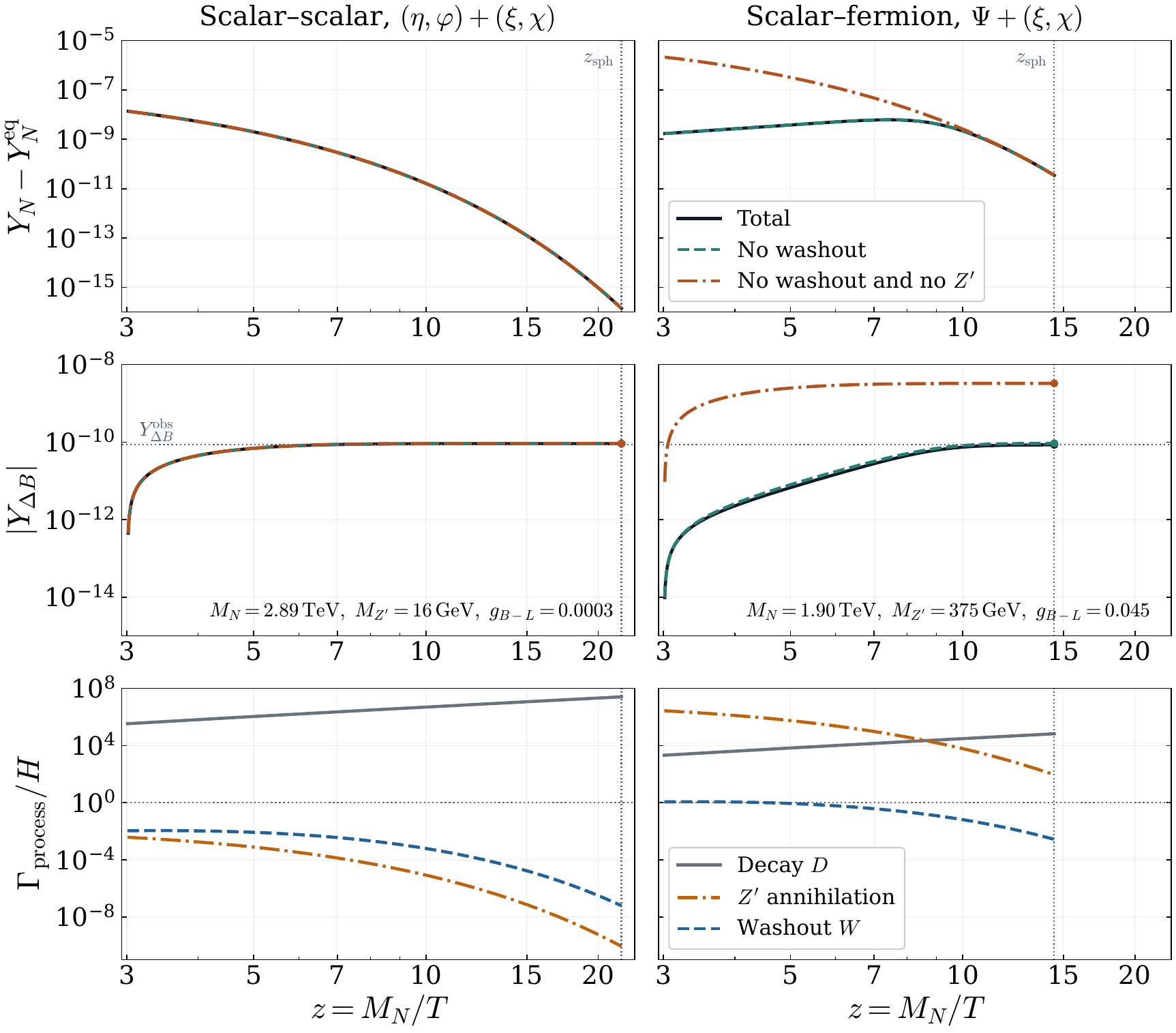}
    \caption{Evolution of the departure of the heavy-neutrino abundance from its equilibrium value (left), the absolute value of the baryon asymmetry (center), and the relevant interaction rates normalized to the Hubble expansion rate (right) as a function of $z \equiv M_N/T$. The upper and lower panels correspond to representative scalar--scalar and scalar--fermion DM configurations, respectively. The corresponding benchmark parameter values are collected in Table~\ref{tab:benchmark_importance} of Appendix~\ref{App:benchmarks_points}. The solid black curves correspond to the full calculation, while the dashed green and dash-dotted orange curves are obtained by neglecting the washout contribution and by neglecting both the washout and the $Z'$-mediated annihilation contributions, respectively. The horizontal dotted lines indicate the observed baryon asymmetry $Y_{\Delta B}^{\rm obs}=8.7\times10^{-11}$ (central panels) and the equality between the interaction rate and the Hubble expansion rate (right panels). The vertical dotted lines indicate sphaleron freeze-out.}
    \label{fig:leptogenesis_evolution}
\end{figure}
To illustrate the interplay between the different processes entering the Boltzmann equations, in Fig.~\ref{fig:leptogenesis_evolution} we show the thermal evolution of two representative points corresponding to scalar--scalar and scalar--fermion DM configurations. Both points successfully reproduce the observed DM relic abundance and baryon asymmetry while satisfying the neutrino oscillation, cLFV, and LEP constraints.

\begin{figure}[t!]
    \centering
    \includegraphics[width=\textwidth]
    {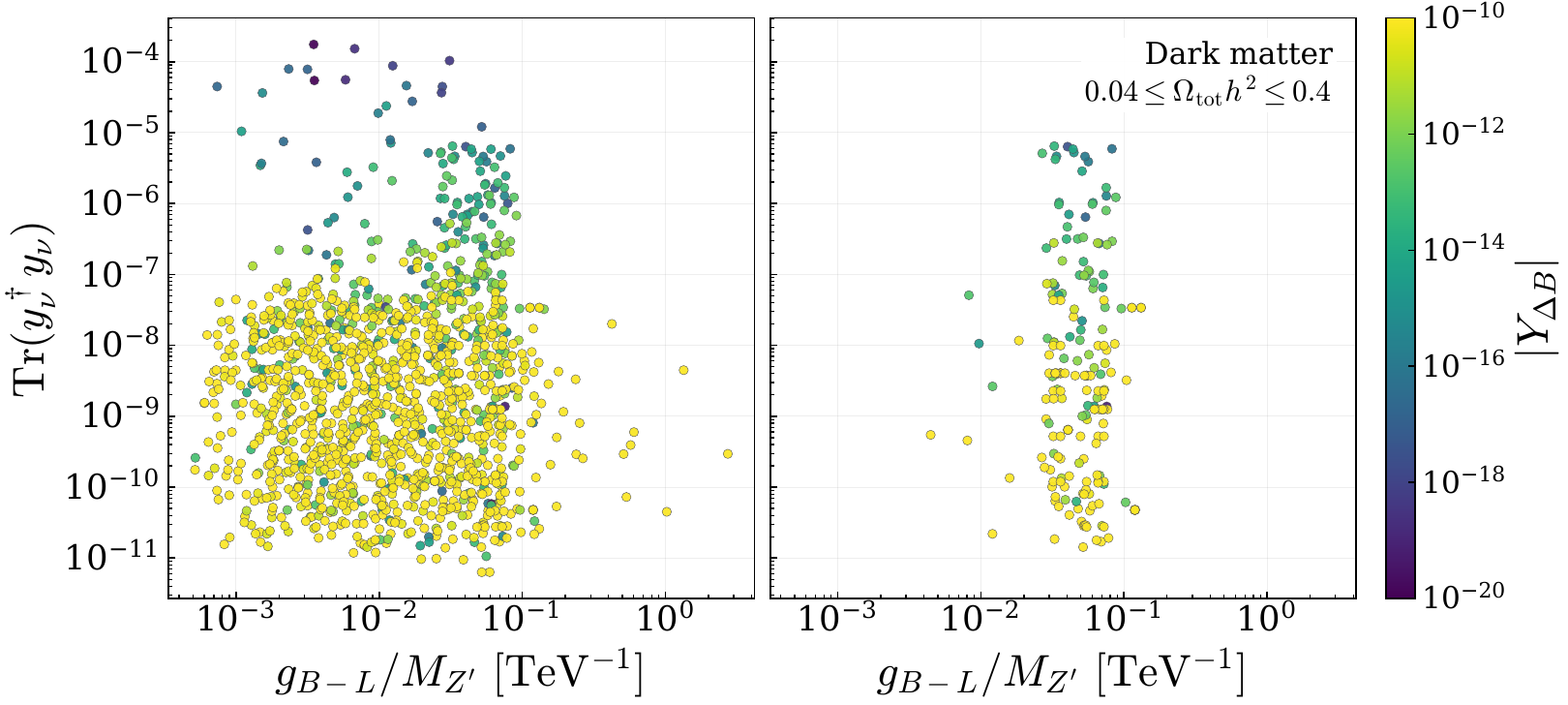}
    \caption{Absolute value of the baryon asymmetry $|Y_{\Delta B}|$ in the $[g_{B-L}/M_{Z'}, \operatorname{Tr}(y_\nu^\dagger y_\nu)]$ plane. The left panel shows the results before imposing the DM relic abundance requirement, while the right panel shows the subset of points satisfying $0.04 \leq \Omega_{\rm tot}h^2 \leq 0.4$. The color scale indicates the resulting baryon asymmetry.}
    \label{fig:leptogenesis_DM}
\end{figure}
In Fig.~\ref{fig:leptogenesis_DM}, we show the resulting baryon asymmetry in the plane spanned by $g_{B-L}/m_{Z'}$ and $\mathrm{Tr}(y_\nu^\dagger y_\nu)$, before and after imposing the DM relic abundance requirement. We observe that larger neutrino Yukawa couplings generally lead to a smaller baryon asymmetry, whereas successful leptogenesis can be achieved over a broad range of gauge interaction strengths. Requiring a DM relic abundance close to the observed value significantly restricts the preferred range of $g_{B-L}/m_{Z'}$, while still allowing for successful leptogenesis.

In the scalar--scalar scenario, both the washout and the $Z'$-mediated annihilation contributions have a negligible impact on the final baryon asymmetry. In contrast, in the scalar--fermion scenario, the $Z'$-mediated processes significantly reduce the departure of the heavy-neutrino abundance from its equilibrium value, suppressing the resulting baryon asymmetry by more than one order of magnitude. The washout contribution remains subdominant in both benchmark points.

\section{Conclusions} \label{Sec:Conclusions}
In this work, we have investigated the cosmological implications of a dynamical scotogenic realization of the linear and inverse seesaw mechanisms. In this framework, the small lepton-number-violating parameters responsible for the generation of active-neutrino masses arise at the two-loop level, while the residual discrete symmetries ensure the stability of two independent dark matter sectors as well as the radiative nature of the above mentioned low scale seesaw mechanisms. Furthermore, the pseudo-Dirac nature of the heavy neutrinos provides the necessary ingredients for resonant leptogenesis at the TeV scale.

Regarding DM, we have shown that the model accommodates a rich phenomenology compatible with relic abundance and direct detection constraints, allowing for both single-component and multi-component configurations involving scalar and fermionic candidates. Among the points reproducing the observed relic abundance, scalar--scalar co-dominant configurations are the most frequently encountered in our numerical scan, followed by those dominated by the lightest scalar state of the $(\eta,\phi)$ sector. Nevertheless, viable configurations involving fermionic dark matter are also found. The relic abundance is determined by the interplay between Higgs-portal interactions, gauge-mediated annihilations, Yukawa interactions, and conversion processes between the two dark sectors.

The additional $U(1)'$ gauge symmetry plays a particularly important role in dark matter phenomenology. In particular, in configurations involving the fermionic candidate $\Psi$, the resonant enhancement of the annihilation cross section in the vicinity of $m_{Z'}\simeq 2m_\Psi$ allows for an efficient depletion of the dark matter abundance while remaining compatible with the constraints arising from LEP.

We have also investigated the generation of the baryon asymmetry of the Universe through the CP-violating decays of the heavy pseudo-Dirac neutrinos. The small lepton-number-violating parameters arising from the radiative realization of the linear and inverse seesaw mechanisms provide a common origin for the smallness of active-neutrino masses, the heavy-neutrino mass splitting, and the CP-violating source. Within the approximations adopted in our analysis, we find that successful leptogenesis can be achieved for heavy neutrino masses at the TeV scale.

An interesting interplay between dark matter and leptogenesis arises from the presence of the $Z'$ boson. While the new gauge interactions can be essential for reducing the dark matter relic abundance, they can simultaneously suppress the generation of the baryon asymmetry by maintaining the heavy neutrinos closer to thermal equilibrium. This effect is relevant for the scalar--fermion benchmark considered in our analysis, for which the inclusion of $Z'$-mediated processes reduces the resulting baryon asymmetry by more than one order of magnitude. Nevertheless, the observed baryon asymmetry can still be reproduced.

\section*{Acknowledgments}
AA and SU acknowledge support from the IN2P3 (CNRS) Master Project, ``Hunting for Heavy Neutral Leptons'' (12-PH-0100). AA acknowledges support from the Institut Universitaire de France (IUF). NB received funding from the grants PID2023-151418NB-I00 funded by MCIU/AEI/10.13039 /501100011033/ FEDER and PID2022-139841NB-I00 of MICIU/AEI/10.13039/501100011033 and FEDER, UE. AECH is supported by ANID-Chile FONDECYT 1261103, 1241855, ANID CCTVal CIA250027, ANID – Millennium Science Initiative Program code ICN2019$\_$044, ICTP through the Associates Programme (2026-2031). AECH thanks IOP for hospitality. This project has received funding and support from the European Union's Horizon 2020  research and innovation programme under the Marie Skłodowska-Curie grant agreement N$^\circ$~101086085-ASYMMETRY.

\appendix
\section{Explicit expressions for the radiative LISS parameters}
\label{app:liss_parameters}
In Section~\ref{sec:fermionic_masses}, we summarized the dynamical realization of the linear and inverse seesaw mechanisms in the model. For completeness, we collect here the explicit two-loop expressions for the lepton-number-violating quantities $\varepsilon$ and $\mu$, associated with the linear and inverse seesaw contributions, respectively.\footnote{A detailed derivation can be found in Ref.~\cite{Abada:2025ozu}.} These are given by
\begin{align}
\varepsilon_i &=
\sum_{s=1}^2\sum_{p=1}^2
\frac{
(y_\Psi)_{i1}\,
y_\Omega\,y_N\,z_\Omega\,m_\Omega
}{
4(4\pi)^4
}
\int_0^1 d\alpha
\int_0^{1-\alpha} d\beta\,
\frac{1}{\alpha(1-\alpha)}
\nonumber\\
&\quad\times
\Bigg[
(R_{S_R})_{1s}(R_{S_R})_{2s}
(\widetilde R_{S_R})_{1p}(\widetilde R_{S_R})_{2p}
I\!\left(
m_{\Omega_k}^2,
m_{R_sR_{(p+2)}}^2,
m_{R_sI_{(p+2)}}^2
\right)
\nonumber\\
&\hspace{2.0cm}
+
(R_{S_I})_{1s}(R_{S_I})_{2s}
(\widetilde R_{S_I})_{1p}(\widetilde R_{S_I})_{2p}
I\!\left(
m_{\Omega_k}^2,
m_{I_sR_{(p+2)}}^2,
m_{I_sI_{(p+2)}}^2
\right)
\Bigg],
\label{Eq:epsilonterm}
\\[2mm]
\mu &=
\sum_{s=1}^2\sum_{p=1}^2
\frac{
(z_\Psi)_1\,
y_\Omega\,z_\Omega\,y_N\,m_\Omega
}{
4(4\pi)^4
}
\int_0^1 d\alpha
\int_0^{1-\alpha} d\beta\,
\frac{1}{\alpha(1-\alpha)}
\nonumber\\
&\quad\times
\Bigg[
(R_{S_R})_{2s}(R_{S_R})_{2s}
(\widetilde R_{S_R})_{1p}(\widetilde R_{S_R})_{2p}
I\!\left(
m_{\Omega_k}^2,
m_{R_sR_{(p+2)}}^2,
m_{R_sI_{(p+2)}}^2
\right)
\nonumber\\
&\hspace{2.0cm}
-
(R_{S_I})_{2s}(R_{S_I})_{2s}
(\widetilde R_{S_I})_{1p}(\widetilde R_{S_I})_{2p}
I\!\left(
m_{\Omega_k}^2,
m_{I_sR_{(p+2)}}^2,
m_{I_sI_{(p+2)}}^2
\right)
\Bigg].
\label{Eq:muterm}
\end{align}

The two-loop function appearing in
Eqs.~\eqref{Eq:epsilonterm} and~\eqref{Eq:muterm} can be written as
\cite{Kajiyama:2013rla,Hernandez:2021xet}
\begin{equation}
I(m_1^2,m_2^2,m_3^2)
=
\frac{
m_1^2m_2^2\ln\!\left(\dfrac{m_2^2}{m_1^2}\right)
+
m_2^2m_3^2\ln\!\left(\dfrac{m_3^2}{m_2^2}\right)
+
m_3^2m_1^2\ln\!\left(\dfrac{m_1^2}{m_3^2}\right)
}{
(m_1^2-m_2^2)(m_1^2-m_3^2)
}\,,
\label{eq:two_loop_function}
\end{equation}
where
\begin{equation}
m_{a_k b_l}^2
=
\frac{
\beta\,m_{(S_k)_a}^2
+
\alpha\,m_{(S_l)_b}^2
}{
\alpha(1-\alpha)
},
\qquad
k,l=1,2,
\qquad
a,b\in\{R,I\}.
\label{eq:feynman_mass}
\end{equation}
Here, $R_{S_{R/I}}$ and $\widetilde R_{S_{R/I}}$ are the rotation matrices relating the interaction eigenstates to the physical CP-even and CP-odd scalar states of the $(\eta,\varphi)$ and $(\xi,\chi)$ systems, respectively, as defined in Eqs.~\eqref{eq:R} and~\eqref{eq:R_tilde}. 

\section{Numerical scan and parameter selection} \label{app:numerical_scan}
Following the strategy introduced in Ref.~\cite{Abada:2026ons}, we use a machine-learning approach to identify the model parameters with the largest impact on the DM relic abundance and on the baryon asymmetry. We first generate an exploratory sample of the entire parameter space and use it to train a Random Forest regressor~\cite{Breiman:2001RandomForests}, taking the model parameters and derived quantities entering the scan as features and building the target to distinguish regions compatible with the observed relic density, $\Omega_{\rm tot} h^2 \simeq 0.12$~\cite{Planck:2018vyg}. For leptogenesis, we train a second regressor for the the observed baryon asymmetry, $Y_{\Delta B}\simeq 8.7\times10^{-11}$~\cite{Planck:2018vyg}. The relative relevance of the different parameters is then assessed through SHAP (SHapley Additive exPlanations) values~\cite{Lundberg:2017SHAP, Lundberg:2018TreeSHAP}, which quantify how strongly each input contributes to the regressor prediction. 

\begin{figure}[t!]
    \centering
    \includegraphics[width=0.86\textwidth]{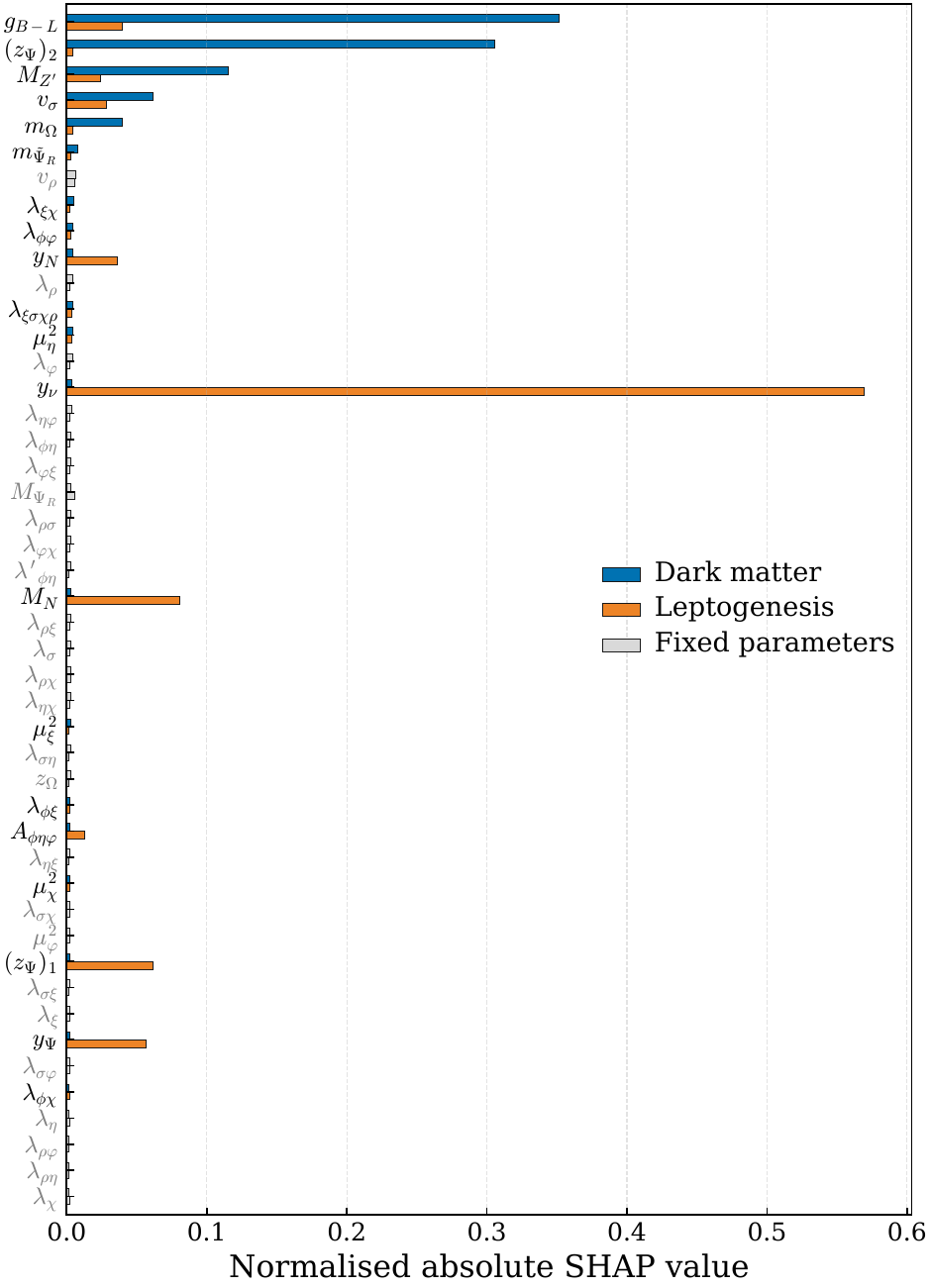}
    \caption{Parameter ranking based on the mean absolute SHAP values for the DM relic abundance (blue) and for the baryon asymmetry (orange). Parameters not varied in the final scan are displayed in grey.}
    \label{Fig:shap_importance}
\end{figure}

The hierarchy obtained from the SHAP analysis, shown in Fig.~\ref{Fig:shap_importance}, reveals that the relic-density prediction is primarily controlled by parameters associated with the $U(1)'$ gauge and fermionic sectors. In particular, $g_{B-L}$ and $(z_\Psi)_2$ exhibit the highest SHAP importance, followed by $M_{Z'}$, $v_\sigma$, $m_\Omega$ and $m_{\tilde{\Psi}_R}$. The baryon asymmetry, instead, depends on a largely complementary set of parameters: it is dominated by the neutrino Yukawa coupling $y_\nu$, followed by $M_N$, $(z_\Psi)_1$ and $y_\Psi$, while the gauge-sector parameters $g_{B-L}$, $M_{Z'}$ and $v_\sigma$ play only a secondary role.

This behavior can be understood from the structure of the model. The gauge coupling $g_{B-L}$ and the $Z'$ mass determine the strength and characteristic scale of the gauge interactions connecting the dark sector to the visible sector, and therefore play a central role in setting the annihilation efficiency of the dark states. The symmetry-breaking scale $v_\sigma$ is closely connected to this sector and, in addition, enters several masses and interactions of the new particles. The large importance assigned to $(z_\Psi)_2$ is also expected, since after $U(1)'$ breaking it determines the Majorana mass of $\tilde{\Psi}_R$ through $m_{\tilde{\Psi}_R}=(z_\Psi)_2v_\sigma/\sqrt{2}$. Consequently, $(z_\Psi)_2$, $v_\sigma$, and $m_{\tilde{\Psi}_R}$ characterize closely related features of the fermionic spectrum. The significant importance of $m_\Omega$ originates from its role in the radiative generation of the fermionic DM mass $m_{\Psi_R}$.

For leptogenesis, the hierarchy follows the structure of the Boltzmann equations of Section~\ref{Sec:leptogenesis}. The Yukawa coupling $y_\nu$, through the Dirac mass $m_D=y_\nu v/\sqrt{2}$, sets the decay rate of $N^\pm$ and hence the strength of the washout, and therefore controls the final asymmetry. The mass $M_N$ fixes the temperature at which the asymmetry is produced relative to sphaleron freeze-out. The complex couplings $(y_\Psi)_{i1}$ generate the linear seesaw contribution and provide the CP phases of Eq.~\eqref{eq:CP_phases}. The gauge parameters $g_{B-L}$, $M_{Z'}$ and $v_\sigma$ affect leptogenesis only through the $Z'$-mediated scatterings $N^-N^+\leftrightarrow f\bar f$.

Guided by this ranking, we retain the parameters with the largest SHAP importance, supplemented by a small number of lower-ranked parameters that are necessary to describe the different viable DM scenarios and the interactions connecting them. It is important to note that a low SHAP value does not necessarily imply that a parameter is irrelevant for DM phenomenology. For example, parameters controlling the relative abundance of two viable DM components can determine which component dominates without necessarily inducing a sizable change in the total relic abundance if the effect can be compensated by variations in other parameters. The remaining parameters retained in the final scan therefore probe complementary regions and mechanisms that are not fully captured by a ranking based solely on the total relic abundance. The coupling $\lambda_{\xi\chi}$ directly connects the two dark scalar fields and can modify dark-sector annihilation and conversion processes, while $\lambda_{\phi\varphi}$ provides a Higgs portal for the $\varphi$ sector. Furthermore, $\mu_\eta^2$ and $A_{\phi\eta\varphi}$ determine the mass scale and mixing of the $\eta$--$\varphi$ system, while $y_N$ connects the $\varphi$ and neutral-fermion sectors. Therefore, these parameters can modify the composition of the dark sector, the relative abundance of its different components, or the relevance of the coannihilation and conversion processes, without necessarily producing a large variation in $\Omega_{\rm tot} h^2$. The parameters relevant for leptogenesis, $y_\nu$, $M_N$, $(z_\Psi)_1$, and $y_\Psi$, are also varied in the scan, since they are fixed by the neutrino oscillation data and the baryon asymmetry rather than by the relic abundance. The model parameters were varied over the following ranges: 
\[
\begin{gathered}
  g_{B-L}\in[10^{-5},4\pi],\qquad
  v_\sigma\in[10^2,10^6]~\mathrm{GeV},\qquad
  v_\rho\in[10,10^5]~\mathrm{GeV},
\end{gathered}
\]
\[
\begin{gathered}
  M_N\in[0.4,30]~\mathrm{TeV},\qquad
  m_\Omega\in[20,10^5]~\mathrm{GeV},
\end{gathered}
\]
\[
\begin{gathered}
  M_{Z'}\in[10^{-3},3\times10^6]~\mathrm{GeV},\quad
  m_{\tilde\Psi_R}\in[10^{-4},3\times10^6]~\mathrm{GeV},\quad
  0<M_{\Psi_R}\leq3\times10^6~\mathrm{GeV},
\end{gathered}
\]
\[
\begin{gathered}
  \mu_a^2\in[10^2,10^{10}]~\mathrm{GeV}^2,\qquad
  A_{\phi\eta\varphi}\in[-10^{10},10^{10}]~\mathrm{GeV},
\end{gathered}
\]
\[
\begin{gathered}
  \lambda_b\in[10^{-4},3],\qquad
  \lambda_{ab},\ \lambda'_{\phi\eta},\
  \lambda_{\xi\sigma\chi\rho}\in[-4\pi,4\pi],
\end{gathered}
\]
\[
\begin{gathered}
  \|y_\nu\|\in[10^{-13},2\times10^{-2}],\qquad
  |y_N|\in[10^{-6},4\pi],\qquad
  |z_\Omega|\in[10^{-8},4\pi],
\end{gathered}
\]
\[
\begin{gathered}
  |(z_\Psi)_2|\in[10^{-5},4\pi],\qquad
  \|y_\Psi\|,\ |(z_\Psi)_1|\in[0,4\pi].
\end{gathered}
\]

\section{Explicit expressions for leptogenesis}
\label{app:leptogenesis_rates}
The coefficients entering the Boltzmann equations in Section~\ref{Sec:leptogenesis} are given by
\begin{align}
    D(z)&=D^N(z), \qquad S(z)=S_Z(z),
    \label{eq:decay_scattering_rates}\\
    W(z)&=W_{\rm ID}^N(z).
    \label{eq:washout_rate}
\end{align}
We define~\cite{Buchmuller:2004nz}
\begin{align}
    N_{N^\pm}^{\rm eq}(z)
    &=\frac{z^2K_2(z)}{\zeta(3)},
    \qquad
    N_\ell^{\rm eq}=\frac{1}{\zeta(3)},
    \nonumber\\
    \nonumber\\
    S_Z(z)&=\frac{\Gamma_S^Z(z)}{H(T)z},
    \qquad
     \Gamma_S^Z(z)=
    \frac{2\gamma_S^Z(z)}
    {n_{N^\pm}^{\rm eq}(z)}
    \left(
        1+\frac{N_{N^\pm}(z)}
        {N_{N^\pm}^{\rm eq}(z)}
    \right),
    \label{eq:lepto_thermal_rates}
\end{align}
Here, $z=M_N/T$, $K_i(z)$ are the modified Bessel functions of the second kind, and the abundances are normalized to the photon number density $n_\gamma = 2\, \zeta(3)\, T^3/\pi^2$. Assuming Maxwell--Boltzmann statistics, $N_{N^\pm}^{\rm eq}$ includes both heavy Majorana neutrinos, while $N_\ell^{\rm eq}$ accounts for one SM lepton doublet, excluding antileptons. During radiation domination,
\begin{equation} \label{eq:Hubble_lepto}
    H(T) \simeq 1.66\, \sqrt{g_\star}\, \frac{T^2}{M_{\rm Pl}}\,,
\end{equation}
with $M_{\rm Pl} \simeq 1.22 \times 10^{19}$~GeV and $g_\star = 106.75$.

Within the late-time approximation of Refs.~\cite{Garbrecht:2014aga, Dev:2017wwc}, heavy-neutrino correlations are incorporated into the effective decay and inverse-decay washout coefficients as
\begin{align}
    D^N(z)
    &=
    Kz\frac{K_1(z)}{K_2(z)}
    \left[
        1-\frac{
        (\operatorname{Re}\Gamma_{-+})^2
        }{
        \overline{\Gamma}^{\,2}+(\Delta M)^2
        }
    \right],
    \label{eq:lepto_decay_rate}
    \\[2mm]
    W_{\rm ID}^N(z)
    &=
    \frac{1}{6}Kz^3K_1(z)
    \left[
        1-\frac{
        (\operatorname{Im}\Gamma_{-+})^2
        }{
        \overline{\Gamma}^{\,2}+(\Delta M)^2
        }
    \right].
    \label{eq:lepto_washout_rate}
\end{align}
The factor $1/6$ follows from the inverse-decay normalization and the assumption of equal asymmetries in the three lepton flavors. Spectator effects are neglected.

In the pseudo-Dirac limit, the opposite $U(1)'$ charges of $\nu_R$ and $N_R$ lead to an off-diagonal gauge interaction between the two heavy Majorana neutrinos. The corresponding reaction density is
\begin{equation}
    \gamma_S^Z(z) = \sum_f\gamma_{N^-N^+\leftrightarrow f\bar f}(z)\,,
    \label{eq:lepto_reaction_densities}
\end{equation}
where the sum runs over all SM fermions. For a generic process $ab\leftrightarrow cd$,
\begin{equation}
    \gamma_{ab\leftrightarrow cd}
    =
    \frac{T}{64\pi^4}
    \int_{s_{\min}}^\infty ds\,
    \sqrt{s}\,
    \widehat{\sigma}_{ab\leftrightarrow cd}(s)
    K_1\!\left(\frac{\sqrt{s}}{T}\right),
    \label{eq:lepto_thermal_reaction_density}
\end{equation}
with $s_{\min}=\max[(m_a+m_b)^2,(m_c+m_d)^2]$. In the common-mass approximation, the reduced cross section, including the initial-state spin multiplicities, reads
\begin{equation}
    \widehat{\sigma}_Z(s) =8\, (s - 4M_N^2)\, \sigma_Z(s),
    \label{eq:lepto_reduced_cross_section}
\end{equation}
where the spin-averaged cross section summed over SM fermions is
\begin{align}
    \sigma_Z(s)
    &=
    \frac{
        g_{B-L}^4(s+2M_N^2)
    }{
        12\pi\left[
        (s-m_{Z'}^2)^2+m_{Z'}^2\Gamma_{Z'}^2
        \right]
    }
    \nonumber\\
    &\quad\times
    \sum_f w_f
    \left(1+\frac{2m_f^2}{s}\right)
    \frac{\beta_f(s)}{\beta_N(s)}
    \Theta(s-4m_f^2),
    \label{eq:lepto_Zprime_cross_section}
\end{align}
with $\beta_i(s)=\sqrt{1-4m_i^2/s}$ and $w_f=N_c^fQ_f^2$ for Dirac fermions, where $N_c^f$ and $Q_f$ are their color multiplicity and $U(1)'$ charge, respectively. For left-handed SM neutrinos, $w_\nu=Q_\nu^2/2$.

Retaining only the SM fermionic contributions to the $Z'$ decay width, we obtain
\begin{align}
    \Gamma_{Z'}
    &\simeq
    \frac{g_{B-L}^2m_{Z'}}{12\pi}
    \sum_f w_f
    \left(1+\frac{2m_f^2}{m_{Z'}^2}\right)
    \nonumber\\
    &\quad\times
    \beta_f(m_{Z'}^2)
    \Theta(m_{Z'}-2m_f).
    \label{eq:lepto_Zprime_width}
\end{align}

\section{Benchmark points}
\label{App:benchmarks_points}
In this appendix, we collect in Table~\ref{tab:benchmark_importance} the values of the model parameters that define the two benchmark scenarios shown in Fig.~\ref{fig:leptogenesis_evolution}.
\begin{table}[!htbp]
\centering
\small
\setlength{\tabcolsep}{4pt}
\renewcommand{\arraystretch}{1.1}
\begin{tabular*}{\linewidth}{@{\extracolsep{\fill}}lrr@{\qquad}lrr@{}}
\hline
Parameter & $(\eta,\varphi)+(\xi,\chi)$ & $\Psi+(\xi,\chi)$ & Parameter & $(\eta,\varphi)+(\xi,\chi)$ & $\Psi+(\xi,\chi)$ \\
\hline\hline
$g_{B-L}$ & $3.0\times10^{-4}$ & $0.045$ & $\lambda_{\rho\xi}$ & $1.6$ & $2.2$ \\
$(z_\Psi)_2$ & $0.32$ & $0.71$ & $\lambda_\sigma$ & $0.046$ & $0.18$ \\
$M_{Z'}\ [\mathrm{GeV}]$ & $16$ & $3.8\times10^{2}$ & $\lambda_{\rho\chi}$ & $-1.8\times10^{-3}$ & $-5.0\times10^{-3}$ \\
$v_\sigma\ [\mathrm{GeV}]$ & $2.7\times10^{4}$ & $4.2\times10^{3}$ & $\lambda_{\eta\chi}$ & $1.2$ & $-4.4\times10^{-4}$ \\
$m_\Omega\ [\mathrm{GeV}]$ & $2.2\times10^{4}$ & $7.9\times10^{4}$ & $\mu^2_\xi\ [\mathrm{GeV}^2]$ & $2.6\times10^{6}$ & $9.8\times10^{5}$ \\
$m_{\tilde\Psi_R}\ [\mathrm{GeV}]$ & $6.1\times10^{3}$ & $2.1\times10^{3}$ & $\lambda_{\sigma\eta}$ & $-9.4\times10^{-3}$ & $-4.6\times10^{-3}$ \\
$v_\rho\ [\mathrm{GeV}]$ & $3.8\times10^{4}$ & $1.6\times10^{4}$ & $z_\Omega$ & $3.0$ & $2.2$ \\
$\lambda_{\xi\chi}$ & $1.2$ & $-2.9\times10^{-4}$ & $\lambda_{\phi\xi}$ & $-0.098$ & $0.81$ \\
$\lambda_{\phi\varphi}$ & $0.90$ & $0.72$ & $A_{\phi\eta\varphi}\ [\mathrm{GeV}]$ & $-2.6\times10^{6}$ & $4.9\times10^{5}$ \\
$y_N$ & $3.5\times10^{-3}$ & $5.0\times10^{-4}$ & $\lambda_{\eta\xi}$ & $0.95$ & $1.1$ \\
$\lambda_\rho$ & $0.015$ & $0.15$ & $\mu^2_\chi\ [\mathrm{GeV}^2]$ & $2.2\times10^{5}$ & $2.6\times10^{4}$ \\
$\lambda_{\xi\sigma\chi\rho}$ & $1.6$ & $1.4$ & $\lambda_{\sigma\chi}$ & $1.9$ & $1.7$ \\
$\mu^2_\eta\ [\mathrm{GeV}^2]$ & $2.1\times10^{8}$ & $6.3\times10^{6}$ & $\mu^2_\varphi\ [\mathrm{GeV}^2]$ & $6.0\times10^{5}$ & $3.5\times10^{7}$ \\
$\lambda_\varphi$ & $7.9\times10^{-3}$ & $0.094$ & $(z_\Psi)_1$ & $6.0\times10^{-9}$ & $1.9\times10^{-10}$ \\
$y_\nu$ & $1.1\times10^{-4}$ & $6.9\times10^{-6}$ & $\lambda_{\sigma\xi}$ & $-0.029$ & $-8.1\times10^{-3}$ \\
$\lambda_{\eta\varphi}$ & $2.1$ & $-2.6\times10^{-3}$ & $\lambda_\xi$ & $0.42$ & $0.018$ \\
$\lambda_{\phi\eta}$ & $-0.019$ & $-4.3\times10^{-3}$ & $y_\Psi$ & $5.9\times10^{-4}$ & $2.2$ \\
$\lambda_{\varphi\xi}$ & $2.7$ & $0.093$ & $\lambda_{\sigma\varphi}$ & $3.0$ & $2.2$ \\
$M_{\Psi_R}\ [\mathrm{GeV}]$ & $2.6\times10^{3}$ & $1.9\times10^{2}$ & $\lambda_{\phi\chi}$ & $2.2$ & $0.79$ \\
$\lambda_{\rho\sigma}$ & $0.010$ & $-0.092$ & $\lambda_\eta$ & $0.032$ & $3.7\times10^{-3}$ \\
$\lambda_{\varphi\chi}$ & $-1.1\times10^{-3}$ & $-3.5\times10^{-3}$ & $\lambda_{\rho\varphi}$ & $-6.1\times10^{-4}$ & $0.43$ \\
$\lambda'_{\phi\eta}$ & $-0.019$ & $-1.4\times10^{-3}$ & $\lambda_{\rho\eta}$ & $-0.011$ & $1.2$ \\
$M_N\ [\mathrm{GeV}]$ & $2.9\times10^{3}$ & $1.9\times10^{3}$ & $\lambda_\chi$ & $3.1\times10^{-3}$ & $9.6\times10^{-4}$ \\
\hline
\end{tabular*}
\caption{Parameter values for the benchmark scenarios shown in Fig.~\ref{fig:leptogenesis_evolution}.}
\label{tab:benchmark_importance}
\end{table}

\newpage
\bibliographystyle{JHEP}
\bibliography{biblio}
\end{document}